\documentclass[10pt,a4paper]{article}

\usepackage[a4paper,margin=25mm]{geometry}
\usepackage[T1]{fontenc}
\usepackage[utf8]{inputenc}
\usepackage{lmodern}
\usepackage[USenglish]{babel}
\usepackage{microtype}

\usepackage{amsmath,amssymb,amsthm}
\usepackage[short]{optidef}
\usepackage{dsfont,mathtools,mathdots,bm}

\usepackage[vlined,boxed]{algorithm2e}
\SetKwFor{For}{for}{:}{}
\usepackage{
    subcaption,
    csquotes,
    float,
    pgfplots,
    tikz,
    xspace,
    xcolor
}
\pgfplotsset{compat=1.18}
\usetikzlibrary{calc, fpu, decorations}

\definecolor{blue}{HTML}{0072B2}
\definecolor{lightblue}{HTML}{56B4E9}
\definecolor{rose}{HTML}{CC79A7}
\definecolor{red}{HTML}{D55E00}
\definecolor{orange}{HTML}{E69F00}
\definecolor{yellow}{HTML}{F0E442}
\definecolor{green}{HTML}{009E73}

\usepackage[hidelinks]{hyperref}
\usepackage{thmtools,thm-restate}

\declaretheorem[name=Theorem,numberwithin=section]{theorem}
\declaretheorem[name=Lemma,sibling=theorem]{lemma}
\declaretheorem[name=Proposition,sibling=theorem]{proposition}
\declaretheorem[name=Definition,sibling=theorem,style=definition]{definition}

\NewDocumentCommand{\setautorefnames}{}{%
    \def\sectionautorefname{Section}%
    \def\subsectionautorefname{Section}%
    \def\equationautorefname{Equation}%
    \def\algorithmautorefname{Algorithm}%
}
\addto\extrasenglish{\setautorefnames}
\addto\extrasUSenglish{\setautorefnames}
\AtBeginDocument{\setautorefnames}

\NewDocumentCommand{\N}{s}{\mathds{N}\IfBooleanT{#1}{_0}}
\NewDocumentCommand{\Z}{s}{\mathds{Z}\IfBooleanT{#1}{_{\ge0}}}
\ExplSyntaxOn
\clist_new:N \l_math_r_dimen_clist
\NewDocumentCommand{\R}{s o}{
    \mathds{R}
    \IfBooleanT{#1}{ \sb{ \ge 0 } }
    \IfValueT{#2}{
        \sp {
            \clist_set:Nn \l_math_r_dimen_clist {#2}
            \clist_use:Nn \l_math_r_dimen_clist { \times }
        }
    }
}
\ExplSyntaxOff

\DeclareMathOperator{\Tnum}{\mathcal{T}}
\DeclareMathOperator*{\argmax}{arg\,max}

\NewDocumentCommand{\safeSC}{m}{\textnormal{\textsc{#1}}}

\NewDocumentCommand{\ALG}{}{\safeSC{Alg}\xspace}
\NewDocumentCommand{\Scaling}{}{\safeSC{Scaling}\xspace}
\NewDocumentCommand{\Greedy}{}{\safeSC{Greedy}\xspace}
\NewDocumentCommand{\OPT}{}{\safeSC{Opt}\xspace}
\NewDocumentCommand{\OPTk}{O{}}{\ensuremath{\pi^\star_{#1}}\xspace}
\NewDocumentCommand{\GeneralPHDProblem}{}{\safeSC{IncSelection}\xspace}
\NewDocumentCommand{\PHDProblem}{}{\ensuremath{\GeneralPHDProblem_{\mathrm{dec}}}\xspace}
\NewDocumentCommand{\ALGPerm}{}{\ensuremath{\pi^{\ALG}}\xspace}
\NewDocumentCommand{\SCALINGPerm}{o}{%
    \ensuremath{\IfNoValueTF{#1}{\pi^{\safeSC{Sc}}}{\PhaseValue[\le #1][\pi^{\safeSC{Sc}}]}}\xspace
}
\DeclareMathOperator{\Perm}{Perm}

\NewDocumentCommand{\Tk}{O{k} O{\pi}}{
    \ensuremath{F_{#1}(#2)}
}

\newcommand{\ultriangle}{\tikz[baseline=(X.base)]{
        \node[inner sep=0pt, outer sep=0pt] (X) {\phantom{X}};
        \draw[yshift=0.05em] (X.south west) -- (X.north west) -- (X.north east) -- cycle;
    }}
\newcommand{\urtriangle}{\tikz[baseline=(X.base)]{
        \node[inner sep=0pt, outer sep=0pt] (X) {\phantom{X}};
        \draw[yshift=0.05em] (X.north west) -- (X.north east) -- (X.south east) -- cycle;
    }}
\newcommand{\lltriangle}{\tikz[baseline=(X.base)]{
        \node[inner sep=0pt, outer sep=0pt] (X) {\phantom{X}};
        \draw[yshift=0.05em] (X.south west) -- (X.north west) -- (X.south east) -- cycle;
    }}
\newcommand{\lrtriangle}{\tikz[baseline=(X.base)]{
        \node[inner sep=0pt, outer sep=0pt] (X) {\phantom{X}};
        \draw[yshift=0.05em] (X.south west) -- (X.north east) -- (X.south east) -- cycle;
    }}

\ExplSyntaxOn
\NewDocumentCommand{\invertableTriangle}{m}
{
    \str_case:nnF {#1}
    {
        {upperleft} {\ultriangle}
            {upperright}{ \urtriangle }
            {lowerleft} { \lltriangle }
            {lowerright}{ \lrtriangle }
    }
    { \GenericError{}{Error:~Version~'#1'~not~recognized, expected one of {upperleft, upperright, lowerleft, lowerright}}{}{} }
}
\ExplSyntaxOff
\NewDocumentCommand{\PhaseValue}{O{t} O{\pi}}{
    \mathcal{P}_{#1}(#2)
}
\NewDocumentCommand{\PhaseTriangle}{O{upperleft} O{t} O{i,j}}{
    \invertableTriangle{#1}_{#2}({#3})
}

\NewDocumentCommand{\intd}{O{x}}{\,\mathrm d#1}

\NewDocumentCommand{\raggedtriangle}{
    s 
    D<>{lightgray} 
    m 
    m 
    O{} 
    O{semithick} 
}{
    \fill[fill=#2, draw=black, #6]
    (#3)
    \foreach \i in {0,...,\numexpr#4-1\relax} {
            -- ($(#3)+(\IfBooleanTF{#1}{\i+1}{\i}, \IfBooleanTF{#1}{\i}{\i+1})$)
            -- ($(#3)+(\i+1,\i+1)$)
        }
    -- ($(#3)+(#4,#4)$)
    -- ($(#3)+(\IfBooleanTF{#1}{0}{#4}, \IfBooleanTF{#1}{#4}{0})$)
    -- cycle;
    \node[font=\footnotesize] at ($(#3) + (\IfBooleanTF{#1}{2*#4/5}{3*#4/5}, \IfBooleanTF{#1}{4*#4/5}{#4/5})$) {#5};
}

\renewcommand{\epsilon}{\varepsilon}

\ExplSyntaxOn
\box_new:N \l_widesign_max_box
\NewDocumentCommand{\maxwidth}{m}
{
    \hbox_set:Nn \l_widesign_max_box { $\scriptstyle #1$ }
}
\NewDocumentCommand{\widesign}{O{}m}
{
    \mathrel {
        \hbox_to_wd:nn { \box_wd:N \l_widesign_max_box }
        {
            \hss
            $\overset{\mathclap{#1}}{#2}$
            \hss
        }
    }
}
\ExplSyntaxOff

\title{Cumulative Incremental Maximization\texorpdfstring{\\}{ }of Decreasing Sequences}
\author{
    Julian Born\thanks{Technical University of Darmstadt, Germany. \texttt{\{born,disser,thelen\}@mathematik.tu-darmstadt.de}}
    \and Yann Disser\footnotemark[1]
    \and Maximilian J.\ Stahlberg\thanks{University of Bremen, Germany. \texttt{maximilian.stahlberg@uni-bremen.de}}
    \and Linda Thelen\footnotemark[1]
}
\date{}

\hypersetup{
    pdftitle={Cumulative Incremental Maximization of Decreasing Sequences},
    pdfauthor={Julian Born, Yann Disser, Maximilian J. Stahlberg, Linda Thelen},
    pdfkeywords={incremental optimization, cumulative reward, depreciation, competitive analysis},
}

\begin{document}
\maketitle
\begin{abstract}
    We study an incremental maximization problem in which, in each time step, a new item is selected from a given collection and added to a solution set.
    Each selected item contributes a time-varying reward both at the time of its inclusion and at every subsequent time step.
    We seek a single selection sequence that is incrementally competitive: for every time prefix, the total reward accumulated by the sequence should be close to that of an optimal sequence tailored to that prefix.
    This setting may also be viewed as an online problem in which the only uncertainty is the time horizon.
    We show that if item values can evolve arbitrarily, then, in general, no sequence can extract a constant fraction of the best reward for every prefix.
    In contrast, we provide a scaling algorithm with a competitive ratio of~\(7\) for the case that item values are decreasing.
    We further prove that this algorithm has a competitive ratio of at least~\(4.954\), and that no algorithm can achieve a ratio of~\(1.6\) on all decreasing instances.

\end{abstract}

\section{Introduction}
In combinatorial optimization, the primary focus is typically on computing an optimum solution, while the process of implementing that solution is largely ignored.
In practice, however, budgetary, logistical, or capacity constraints often require implementations to be carried out gradually over extended periods of time.
During this rollout phase, partially completed solutions may already provide a fraction of the eventual benefit. Consequently, the implementation process itself should be taken into account during optimization, seeking a balance between the quality of the final solution and the utility obtained throughout its deployment.

The framework of incremental maximization was introduced by Bernstein et al.~\cite{bernsteinGeneralBoundsIncremental2022} to capture this tradeoff in the context of large-scale infrastructure projects.
It focuses on static objective functions, where the value of a solution depends only on the set of implemented elements and exhibits diminishing returns.
In this paper, we study a dynamic variant of the problem in which the value of a solution also depends on when its elements are implemented.
Such temporal effects arise naturally in many applications.
Examples include expanding a business into new markets, investing in emerging technologies, or allocating scarce medical resources following a mass-casualty event.
In these settings, the contributions of implemented elements often decrease over time.
For instance, the benefit of investing in a technology is typically greatest for early adopters, while the effectiveness of a medical treatment generally declines with treatment delay.
Motivated by such applications, we consider optimization problems with rewards that cumulate but decay over time, and investigate how to schedule implementations to maximize the total accrued value.

Formally, the \GeneralPHDProblem problem asks for an incremental solution $\mathcal S^{(1)} \subset \mathcal S^{(2)} \subset \dots \subset \mathcal S^{(n)}$ to cardinality-constrained maximization problems of the form
\begin{maxi*}
    {}
    {f_k(\mathcal S^{(k)})}
    {}
    {}
    \addConstraint{|\mathcal S^{(k)}|}{= k\,}{}
    \addConstraint{\mathcal S^{(k)}}{\subseteq \mathcal S\,,}{}
\end{maxi*}
with objective functions $f_k \colon 2^{\mathcal S} \to \R_{\geq 0}$ over a finite ground set~$\mathcal S$.
Motivated by the above applications, where contributions of individual decisions are often approximately additive and decay over time, we restrict ourselves to modular objectives, i.e., $f_k(X) = \sum_{s \in X} s_k$, with a sequence of values $(s_1,\dots,s_{|\mathcal S|})$ associated with each element~$s \in \mathcal S$ of the ground set.
We introduce the special case, denoted by \PHDProblem, in which we additionally assume the values $s_i$ to be (weakly) decreasing for every~$s \in \mathcal S$, i.e., $s_1 \geq s_2 \geq \dots \geq s_{|\mathcal S|}$.
We show in \autoref{sec:nonmonotone} that without a restriction, no constant-competitive algorithms exist.

Writing \([n]\coloneqq\{1,\dots,n\}\), an incremental solution may be given by a permutation~$\pi\colon [|\mathcal S|] \to \mathcal S$ that specifies the order in which the elements of the ground set are added to the solution:
We can derive the permutation from the sets by letting $\{\pi(i)\} = \mathcal S^{(i)}\setminus \mathcal S^{(i-1)}$, where $\mathcal S^{(0)} \coloneqq \emptyset$, and recover the nested sets by setting $\mathcal S^{(i)} = \{\pi(1),\dots,\pi(i)\}$.
At a given point in time, we are interested not only in the value of the current solution, but also in the total value achieved by the solution up to that point.
Accordingly, we measure the quality of an incremental solution~$\pi$ in each step by the cumulative objective
\[
    F_k(\pi) \coloneqq \sum_{i=1}^k f_i\bigl(\{\pi(1),\dots,\pi(i)\}\bigr)\,.
\]
The \emph{competitive ratio} of~$\pi$ is given by
\[
    \rho \coloneqq \max_k\frac{F_k^\star}{F_k(\pi)}\,,
\]
where $F_k^\star = \max_\pi F_k(\pi)$ denotes the optimal cumulative solution value for fixed cardinality~$k$.
The competitive ratio of an algorithm for \GeneralPHDProblem for a class of objectives is given by the supremum, taken over all problem instances in that class, of the competitive ratios of its solutions.
A solution or algorithm is said to be $\rho$\emph{-competitive} if its competitive ratio is at most~$\rho$.

We observe that \GeneralPHDProblem can be seen as an online problem, where the only source of uncertainty is the cardinality of the solution---much like in ski rental~\cite{karp1992line}.
The use of the term \emph{competitive ratio} (rather than \emph{approximation factor}) emphasizes that we are interested in the existence of good incremental solutions rather than their computational tractability.

\subsection{Our Results}
Our main result is that \PHDProblem admits constant-competitive incremental solutions.
In particular, despite the dynamic nature of the objective and the requirement of committing to a single implementation order, every instance admits an incremental solution whose cumulative value is within a constant factor of optimal at every cardinality.
\begin{restatable}{theorem}{thmScalingUpperBound}\label{thm:scaling_upper_bound}
    Every instance of \PHDProblem admits a \(7\)-competitive incremental solution, and these solutions can be computed in polynomial time.
\end{restatable}
We obtain this result constructively via the \Scaling algorithm, which computes optimal cumulative solutions for geometrically growing cardinalities~$2^i$ on the remaining set of elements and appends the resulting cumulative solutions to the eventual incremental solution.
The proof of the upper bound is based on covering optimum solutions for every cardinality with~$7$ copies of the incremental solution, using the fact that the included partial solutions are optimal at the time of their inclusion and thus for all later cardinalities, since values are decreasing.

We complement our analysis by exhibiting an asymptotic example for which the scaling algorithm is not $4.954$-competitive.
\begin{restatable}{proposition}{propScalingLowerBound}\label{prop:scaling_lower_bound}
    The competitive ratio of \Scaling for \PHDProblem exceeds \(4.954\).
\end{restatable}
We prove a general lower bound by providing an \PHDProblem instance that cannot be incrementally solved with a competitive ratio of $8/5 = 1.6$ or better.
\begin{restatable}{theorem}{thmGeneralLowerBound}
    \PHDProblem does not admit \(8/5\)-competitive incremental solutions in general.
\end{restatable}
We suspect the optimal competitive ratio to be much closer to the lower bound than to our current upper bound and leave narrowing the gap~$(8/5,7]$ as an open problem.

\subsection{Related Work}
\paragraph*{Incremental Maximization.}
As mentioned above, the incremental analysis framework we use was introduced by Bernstein et al.~\cite{bernsteinGeneralBoundsIncremental2022} with a single static objective function that is not cumulative.
They consider a subclass of set functions with a diminishing returns property, for which they give a \(2.62\)-competitive algorithm.
The property was later generalized by Disser and Weckbecker~\cite{disserIncrementalMaximizationBroad2025} to include subadditive objectives.
Bie\'{n}kowski et al.~\cite{BienkowskiBlikstadByrkaCostaDisserLutz26} show that submodular objectives admit a $1.373$-competitive incremental solution---the first improvement over the greedy guarantee of $\mathrm{e}/(\mathrm{e} - 1) \approx 1.582$.

Incremental guarantees have further been established for specific problems rather than abstract classes of objectives.
For instance, Megow and Mestre~\cite{megowInstancesensitiveRobustnessGuarantees2013} consider incremental packing and covering problems and construct solutions that guarantee a ratio within a factor of \(1+\epsilon\) of the optimal incremental solution for a given instance.
General guarantees are known for incremental packing problems where items that do not fit the remaining capacity while packing are discarded~\cite{DisserKlimmLutzWeckbecker24,DisserKlimmMegowStiller17,KawaseSumitaFukunaga19,KlimmKnaack22}.
Hassin and Rubinstein~\cite{HassinRubinstein02} consider an incremental matching problem, where the final solution is constrained to be a matching.
They tightly establish the deterministic competitive ratio as $\sqrt{2}$, and Matuschke et al.~\cite{MatuschkeSkutellaSoto17} improve this to $\ln(4)$ by allowing randomization.
Fujita et al.~\cite{FujitaKobayashiMakino13} and Kakimura et al.~\cite{KakimuraMakino13} consider extensions of the problem to independence systems.

\paragraph*{Cumulative Objectives.}
Cumulative objectives have been considered in different settings, with a focus on overall rather than incremental performance.

Goemans et al.~\cite{goemansApproximatingIncrementalCombinatorial} consider a setting where elements of a finite ground set~\(E\) are selected over time to produce incremental solutions~\(E_1\subset E_2\subset \cdots \subset E_{|E|}=E\) with~\(|E_i|=i\).
The authors give a polynomial-time algorithm, achieving an approximation guarantee of~\(1.1\) for the cumulative value~\(\sum_{i=0}^{q} v(E_i)\) of arbitrary valuations~\(v\colon 2^E \to \Z*\) in a fixed step \(q\).

Kalinowski et al.~\cite{kalinowskiIncrementalNetworkDesign2015} study a maximum flow variation where one additional network arc is included per step and the objective is the sum of the maximum flow values after each step.
They achieve constant approximation guarantees under restrictions on the arc capacities.
Another incremental maximum flow setting is considered by Hartline and Sharp~\cite{hartlineIncrementalFlow2007}, where flow must be routed through a network with arc capacities increasing over time.
The flow must be arc-wise increasing and the sum of the flows is maximized, but the sum is only considered after the final step.

\paragraph*{Modular Dynamic Objectives.}
Our problem can be viewed as a special case of weighted online matching, online knapsack, or as a scheduling problem, which share the modular objective though they are typically not considered in terms of incremental analysis.

In weighted online matching problems, a set of offline vertices is known to the algorithm in advance.
In each step an online vertex arrives, revealing its incident edges along with their weight, and it must be matched irrevocably to one of the offline vertices.
For a fixed time horizon, \PHDProblem can be seen as a weighted bipartite matching problem, as we discuss in the proof of \autoref{prop:offline_in_polytime}.
The incremental setting can be interpreted as an online version of bipartite matching in which the full graph including all weights is known in advance but the number of vertices that arrive is not.
Because of our cumulative objective, the edge weights also increase in every step in a predetermined manner.
In full generality, no online algorithm with constant competitive ratio exists for edge weighted online matching, unless free disposal\footnote{
    Under free disposal, an already matched offline vertex may be matched to the new online vertex instead.
}
is assumed.
There is a large body of research on variations of this problem~\cite{fahrbachEdgeWeightedOnlineBipartite2022,jinOnlineBipartiteMatching,kesselheimOptimalOnlineAlgorithm2013,raghvendraRobustOptimalOnline2016}.

Multiple variants of dynamic knapsack problems have been studied, e.g.,~\cite{aouad2023approximate,faenza2023approximation}.
In these knapsack problems, items are successively packed until one of the known size thresholds is reached, at which point the newly packed items contribute their value (which changes for each threshold) to the objective.
Finding the optimal permutation is intractable, but a \((2-\epsilon)\)-approximation algorithm is given by Faenza et al.~\cite{faenza2023approximation}.
\GeneralPHDProblem is an incrementally analyzed knapsack problem with unit weights, a threshold after every step, and a cumulative objective.

Our setting can also be understood as a scheduling problem with a single machine, unit processing times, and deterministically decaying rewards, though incremental analysis is not typically used in scheduling.
Dalal et al.~\cite{dalalOptimalSchedulingQueue2005} analyze a queueing system where completing a job yields a random reward that decays exponentially with its completion time.
Similarly, Master et al.~\cite{masterMYOPICPOLICIESNONPREEMPTIVE2018} investigate scheduling on identical machines where completion rewards deteriorate over time, while Master and Bambos~\cite{masterServiceRateControl2015} consider a service rate control problem where unsuccessful service attempts deterministically decrease a job's potential reward.
In all these cases, rewards are non-cumulative and collected only once upon a job's completion.

Outside of machine scheduling, time-varying utilities are prominent in inventory control problems.
Nahmias~\cite{nahmiasPerishableInventoryTheory1982} provides an overview of perishable inventory management variations, where a policy must be determined to order and subsequently store goods to satisfy a given demand.
The value of the goods may decline stochastically or, as in our setting, deterministically, though the objective is neither cumulative nor is the analysis incremental.

\section{Preliminaries}\label{sec:preliminaries}
It will be convenient to represent an instance of \PHDProblem as a matrix \(S\in\R*[n,n]\), where the entry~\(S_{i,j}\) corresponds to the value of the~\(i\)-th item in step~\(j\).\footnote{
    We can assume the matrix to be square by padding it with zeros.
}
We write \(S_i\) for the \(i\)-th row of~\(S\) and understand it as a sequence, so that \(S_i(j)\) denotes the value of the \(i\)-th sequence in step~\(j\).
We interpret an incremental solution as a permutation~\(\pi\in\Perm(n)\) of the row index set~\([n]\) so that the objective becomes
\[
    \Tk = \sum_{i=1}^k\sum_{j=i}^{k} S_{\pi(i)}(j)\,.
\]
The \(n\)-th triangular number \(\Tnum(n)\coloneq \sum_{i=1}^n i = n(n+1)/2\) will be useful for counting the entries of~\(S\) that contribute to the objective value.
We write \(\OPTk[k]\in\argmax_\pi\{\Tk[k]\}\) to denote an optimum permutation of~\([n]\) after \(k\) steps.
\begin{definition}
    An algorithm for \GeneralPHDProblem is \(\rho\)\emph{-competitive} if, for every instance \(S\in\R*[n,n]\) and all time horizons \(k \in [n]\), the permutation~\(\ALGPerm\) produced by the algorithm satisfies
    \[
        \rho \cdot \Tk[k][\ALGPerm] \geq \Tk[k][\OPTk[k]]\,.
    \]
\end{definition}

\section{Intractability of \texorpdfstring{\GeneralPHDProblem}{Incremental Selection from General Sequences}}\label{sec:nonmonotone}
The following example shows that there are instances of \GeneralPHDProblem for which no constant competitive permutation exists.
\begin{proposition}\label{prop:non-monotone_lower_bound}
    \GeneralPHDProblem does not admit incremental solutions with a competitive ratio better than \(\frac n2\) for general \(S\in\R*[n,n]\).
\end{proposition}
\begin{proof}
    Let \(m \coloneqq \lceil\frac n2\rceil\), so that \(2m-1 \le n\).
    We construct an instance \(S\in\R*[n,n]\) where the competitive ratio of every permutation is at least~\(m-\epsilon\) for an arbitrarily fixed \(\epsilon > 0\). This implies the claim since~\(m \ge \frac n2\).
    Formally, we set
    \[
        S_i(j) \coloneqq \begin{cases}
            x^{\min\{i,m\}} & \text{if } j \ge \min\{i,m\}, \\
            0               & \text{otherwise,}
        \end{cases}
    \]
    for some sufficiently large \(x\in\R*\) to be specified later.
    Expressed as a matrix for \(n = 5\), the instance looks as follows:
    \[
        S = \begin{pmatrix}
            x & x   & x   & x   & x   \\
            0 & x^2 & x^2 & x^2 & x^2 \\
            0 & 0   & x^3 & x^3 & x^3 \\
            0 & 0   & x^3 & x^3 & x^3 \\
            0 & 0   & x^3 & x^3 & x^3 \\
        \end{pmatrix}\,.
    \]
    Let~\(\pi\) be some permutation and assume its competitive ratio is less than \(m-\epsilon\).
    In the first step, the only sequence that does not have value~\(0\) is~\(S_1\), so if~\(\pi(1)\ne1\), then~\(\pi\) is not competitive because of the permutation that chooses~\(S_1\) in the first step, contradicting the assumption that the competitive ratio is less than~\(m-\epsilon\).
    Thus, we must have~\(\pi(1)=1\).

    Inductively, we see that~\(\pi(k)=k\) for all \(k\in[m-1]\), since otherwise, the new sequence \(S_{\pi(k)}\) in step \(k\) is zero, and therefore the competitive ratio would be at least
    \[
        \frac{\Tk[k][\OPTk[k]]}{\Tk[k]}
        \ge \frac{
            \sum_{i=1}^k\sum_{j=i}^k S_{i}(j)
        }{
            \sum_{i=1}^{k-1}\sum_{j=i}^k S_{i}(j) + S_{\pi(k)}(k)
        }
        = \frac{
            \sum_{i=1}^k\sum_{j=i}^k x^i
        }{
            \sum_{i=1}^{k-1}\sum_{j=i}^k x^i
        }
        \ge \frac{x^k}{\sum_{i=1}^{k-1} k x^i}
        \xrightarrow{x\to\infty} \infty\,,
    \]
    so we can choose \(x\) sufficiently large to get a contradiction.
    Because \(S_i(m) = x^m\) for all \(i \ge m\), this implies that the value after \(m\) steps is \(\Tk[m] = \sum_{i=1}^{m} (m+1-i)x^i\).
    Consider the solution \(\OPTk = (m, m+1, \ldots, 2m-1)\), which has a value of~\(mx^m\) in step \(m\).
    Thus, the competitive ratio of \(\pi\) is at least
    \[
        \frac{\Tk[m][\OPTk[m]]}{\Tk[m]}
        \ge \frac{\Tk[m][\OPTk]}{\Tk[m]}
        \ge \frac{mx^m}{\sum_{i=1}^{m} (m+1-i) x^i}
        \xrightarrow{x\to\infty} m\,,
    \]
    and thus we can choose~\(x\) sufficiently large so that the competitive ratio of~\(\pi\) is no less than~\(m-\epsilon\), contradicting the assumption.
\end{proof}

\section{Fixed Cardinality}
The main difficulty of \GeneralPHDProblem is that solutions must be competitive in every step.
Indeed, the optimal permutations \OPTk[k] can be computed efficiently.
This result holds regardless of the monotonicity of the rows and relates \GeneralPHDProblem to the maximum weighted matching problem.
\begin{proposition}\label{prop:offline_in_polytime}
    For every instance \(S\in\R*[n,n]\) of \GeneralPHDProblem and every \(k\in[n]\), an optimum permutation \(\OPTk[k]\) can be computed in polynomial time.
\end{proposition}
\begin{proof}
    Let \(S\in\R*[n,n]\) and fix some \(k\in[n]\).
    We can express the problem of finding \(\OPTk[k]\) equivalently as a maximum weighted matching problem.
    We construct the bipartite graph \(G = (U \sqcup V, E)\) where the vertices \(V = \{v_i\mid i \in[n]\}\) and \(U=\{u_j\mid j\in[k]\}\) correspond to sequences and steps, respectively.
    Edges naturally correspond to possible assignments of sequences to steps.
    The edge weight
    \[
        w(v_i, u_j) \coloneqq \sum_{\ell=j}^k S_{i}(\ell)
    \]
    represents the total contribution of \(S_i\) up to step \(k\) when chosen in step \(j\).
    Since \(k\) is fixed, these edge weights are constants and a maximum weighted matching in \(G\) can be computed in polynomial time using, for example, the Hungarian algorithm.
    The permutation \(\pi\) with \(\pi(j) = i\) if \(v_i\) is matched to \(u_j\) in the maximum weighted matching corresponds by definition to \(\OPTk[k]\) for \(S\).
\end{proof}

\section{The Greedy Approach}\label{sec:Greedy}
The most natural approach for \PHDProblem is the local greedy algorithm, which we denote by \Greedy.
In step \(j\), \Greedy chooses from the remaining sequences one of maximum value \(S_i(j)\).
\begin{proposition}
    The competitive ratio of \Greedy for \PHDProblem is at least \(\frac n4\).
\end{proposition}
\begin{proof}
    We use a small \(\epsilon>0\) for tie breaking and consider the matrix \(S\in\R*[n,n]\) with
    \[
        S_i(j) \coloneqq \begin{cases}
            1+i\epsilon & \text{if } j \le n - i + 1, \\
            0           & \text{otherwise},           \\
        \end{cases}\qquad\text{e.g.,}\qquad
        S = \begin{pmatrix}
            1+\epsilon  & 1+\epsilon  & 1+\epsilon \\
            1+2\epsilon & 1+2\epsilon & 0          \\
            1+3\epsilon & 0           & 0          \\
        \end{pmatrix}
    \]
    Since every row is first constant and then drops to zero, the value of each row is decreasing.

    By induction, the maximum value available to \Greedy in iteration \(i\) is \(S_{n - i + 1}(i)=1+(n-i+1)\epsilon\), so \Greedy chooses the sequences in the order \(\pi_{\Greedy} = (n, n-1, \ldots, 1)\).
    Because for every \(j > i\) we have \(S_{n-i+1}(j) = 0\), we obtain
    \[
        \Tk[n][\pi_{\Greedy}]
        = \sum_{i=1}^n \sum_{j=i}^n S_{n-i+1}(j)
        = \sum_{i=1}^n (1+i\epsilon)
        = n + \Tnum(n)\epsilon.
    \]
    In step \(n\), the solution \(\OPTk = (1, 2, \ldots, n)\) has value
    \[
        \Tk[n][\OPTk]
        = \sum_{i=1}^n \sum_{j=i}^n S_{i}(j)
        \ge \sum_{i=1}^{n/2} \sum_{j=i}^n S_{i}(j)
        \ge \sum_{i=1}^{n/2} \sum_{j=i}^{n-i+1} 1
        \ge \sum_{i=1}^{n/2} n - 2i + 2
        = \frac{n^2}{2} - \frac{n}{2}\left(\frac{n}{2}+1\right) + n
        \ge \frac{n^2}{4}.
    \]
    Thus, the competitive ratio of \Greedy is at least
    \[
        \frac{\Tk[n][\OPTk]}{\Tk[n][\pi_\Greedy]}
        \ge \frac{\frac{n^2}{4}}{n + \Tnum(n)\epsilon}
        \ge \frac{n}{4 + 2(n+1)\epsilon}
        \xrightarrow{\epsilon\to 0} \frac{n}{4}\,.\qedhere
    \]
\end{proof}

\section{Scaling Algorithm}
\SetKwInput{KwData}{Input}
\SetKwInput{KwResult}{Output}
\begin{algorithm*}[t]
    \DontPrintSemicolon
    \KwData{matrix \(S\in\R*[n,n]\) with decreasing rows}
    \KwResult{permutation \(\SCALINGPerm\in\Perm(n)\)}
    \vspace{0.5em}\hrule\vspace{0.5em}
    \(\SCALINGPerm\gets ()\)\;
    \For{\(t\gets 0, 1,\ldots,\lfloor\log_2 n\rfloor\)}{
        $\SCALINGPerm\gets\argmax_\pi\left\{\PhaseValue[t] \mid \pi\in\Perm(n), \pi(i) = \SCALINGPerm(i)\;\forall i\in[\omega_{t-1}]\right\}$\;
    }
    \Return \(\SCALINGPerm\)\;

    \caption{A constant-competitive algorithm for \PHDProblem.}
    \label{alg:scaling}
\end{algorithm*}
We next present our main result: a constant competitive ratio can be achieved when all input sequences are decreasing.
We propose a scaling algorithm that works in phases of increasing lengths~\(2^t\) for growing~\(t\in\{0,1,\dots, \lfloor\log_2 n\rfloor\}\).
During each phase, the algorithm follows an optimum permutation for the current phase.
Formally, it optimizes the phase value, which represents the value gained during a phase from sequences chosen in that phase only.
\begin{definition}
    For \(S\in\R*[n,n]\), we define \(\alpha_t \coloneqq \sum_{i=0}^{t-1}2^i+1=2^t\) to be the first and \(\omega_t \coloneqq \min\{\alpha_{t+1}-1, n\}\) to be the last step of phase \(t\in\{0,\ldots, \lfloor\log_2 n\rfloor\}\).
    Furthermore, we call
    \[
        \PhaseValue[t][\pi] = \sum_{i=\alpha_t}^{\omega_t}\sum_{j=i}^{\omega_t} S_{\pi(i)}(j)
    \]
    the \emph{phase value} of a permutation~\(\pi\) in phase~\(t\).
\end{definition}
We refer to this algorithm as \Scaling and define it formally in \autoref{alg:scaling}.
We denote the permutation it produces as \SCALINGPerm.

\subsection{Upper Bound for \texorpdfstring{\Scaling}{Scaling}}\label{sec:upper_bound}
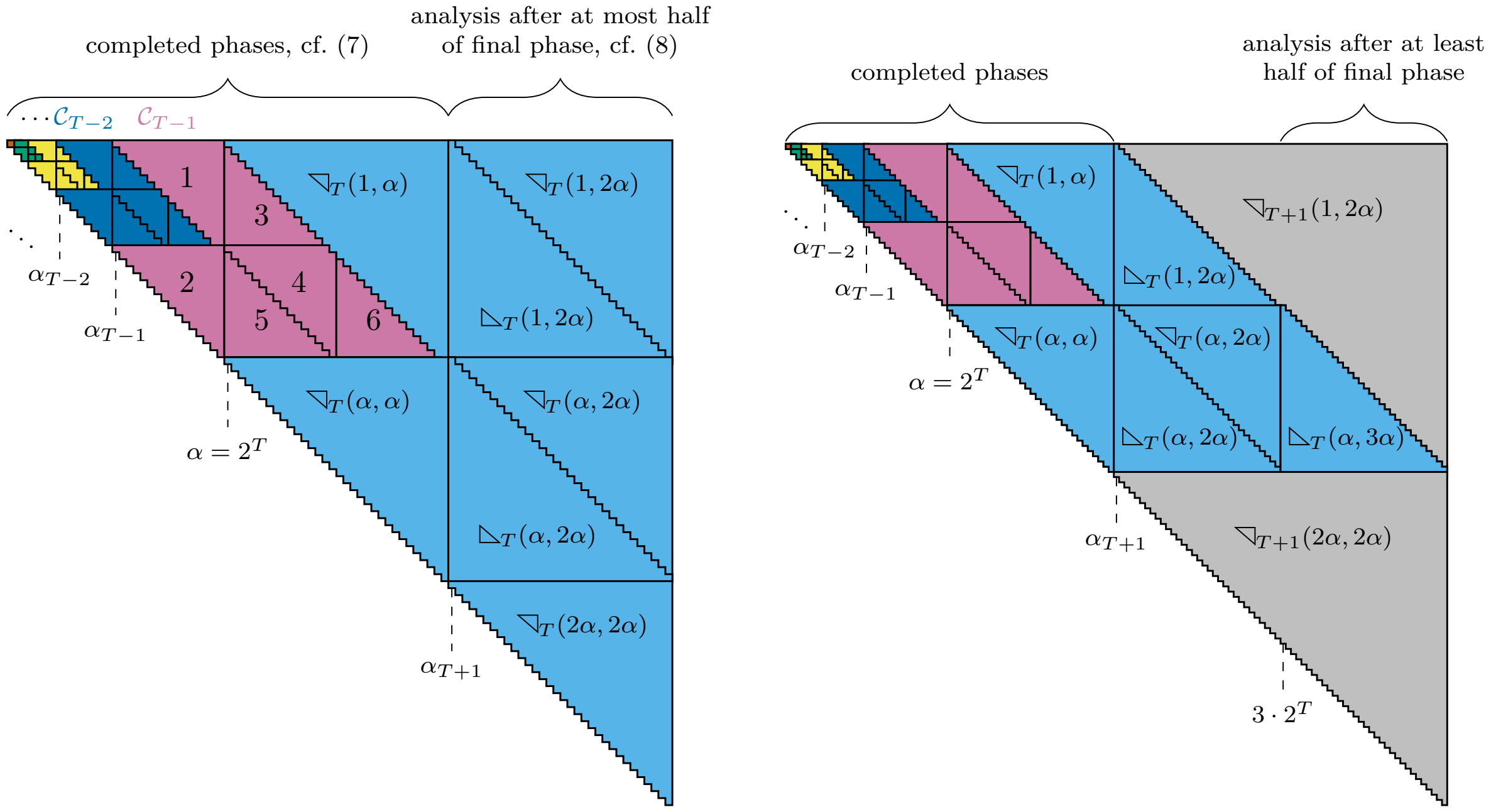
\begin{figure}[t]
    \begin{center}
        \resizebox{0.49\textwidth}{!}{
            \begin{tikzpicture}[x=0.08cm, y=-0.08cm]
                \foreach \c [count=\len from 0] in {red, green, yellow, blue, rose} {
                        \pgfmathtruncatemacro{\n}{2^\len}

                        \raggedtriangle<\c>{\n, 1}{\n}
                        \raggedtriangle<\c>{\n, \n}{\n}
                        \raggedtriangle*<\c>{2*\n, 1}{\n}
                        \raggedtriangle*<\c>{2*\n, \n}{\n}
                        \raggedtriangle<\c>{2*\n, \n}{\n}
                        \raggedtriangle*<\c>{3*\n, \n}{\n}
                    }
                \foreach \i/\l in {8/\alpha_{T-2}, 16/\alpha_{T-1}, 32/\alpha=2^T, 64/\alpha_{T+1}} {
                        \draw[dashed] (\i+0.5, \i+1) -- (\i+0.5, \i+10) node[below, font=\footnotesize] {\(\l\)};
                    }
                \node at (3, 14) [font=\footnotesize] {\(\ddots\)};

                \draw[decorate, decoration={brace, amplitude=12pt}] (1, -2.5) -- (64, -2.5) node[midway, above, yshift=15pt, font=\footnotesize] {completed phases, cf.~\eqref{eq:covering_completed_phases}};
                \draw[decorate, decoration={brace, amplitude=12pt}] (64, -2.5) -- (96, -2.5) node[midway, above, yshift=15pt, align=center, font=\footnotesize] {analysis after at most half\\of final phase, cf.~\eqref{eq:final_phase_covering_case1_alg_t}};

                \node at ($(16, 1) + (2*16/3, 16/3)$) {$1$};
                \node at ($(16, 16) + (2*16/3, 16/3)$) {$2$};
                \node at ($(32, 1) + (16/3, 2*16/3)$) {$3$};
                \node at ($(32, 16) + (2*16/3, 16/3)$) {$4$};
                \node at ($(32, 16) + (16/3, 2*16/3)$) {$5$};
                \node at ($(48, 16) + (16/3, 2*16/3)$) {$6$};
                \node at (24, -2) [font=\footnotesize, rose] {\(\mathcal C_{T-1}\)};
                \node at (12, -2) [font=\footnotesize, blue] {\(\mathcal C_{T-2}\)};
                \node at (5, -2) [font=\footnotesize] {\(\cdots\)};

                \raggedtriangle<lightblue>{32, 1}{32}[$\PhaseTriangle[upperright][T][1, \alpha]$]
                \raggedtriangle<lightblue>{32, 32}{32}[$\PhaseTriangle[upperright][T][\alpha, \alpha]$]
                \raggedtriangle<lightblue>{64, 1}{32}[$\PhaseTriangle[upperright][T][1, 2\alpha]$]
                \raggedtriangle*<lightblue>{64, 1}{32}[$\PhaseTriangle[lowerleft][T][1, 2\alpha]$]
                \raggedtriangle<lightblue>{64, 32}{32}[$\PhaseTriangle[upperright][T][\alpha, 2\alpha]$]
                \raggedtriangle*<lightblue>{64, 32}{32}[$\PhaseTriangle[lowerleft][T][\alpha, 2\alpha]$]
                \raggedtriangle<lightblue>{64, 64}{32}[$\PhaseTriangle[upperright][T][2\alpha, 2\alpha]$]
            \end{tikzpicture}
        }
        \hfill
        \resizebox{0.49\textwidth}{!}{
            \begin{tikzpicture}[x=0.06cm, y=-0.06cm]
                \raggedtriangle{64, 1}{64}[$\PhaseTriangle[upperright][T+1][1, 2\alpha]$]
                \raggedtriangle{64, 64}{64}[$\PhaseTriangle[upperright][T+1][2\alpha, 2\alpha]$]

                \foreach \c [count=\len from 0] in {red, green, yellow, blue, rose, lightblue} {
                        \pgfmathtruncatemacro{\n}{2^\len}

                        \raggedtriangle<\c>{\n, 1}{\n}
                        \raggedtriangle<\c>{\n, \n}{\n}
                        \raggedtriangle*<\c>{2*\n, 1}{\n}
                        \raggedtriangle*<\c>{2*\n, \n}{\n}
                        \raggedtriangle<\c>{2*\n, \n}{\n}
                        \raggedtriangle*<\c>{3*\n, \n}{\n}
                    }
                \draw[decorate, decoration={brace, amplitude=12pt}] (1, 0.5) -- (64, 0.5) node[midway, above, yshift=15pt, font=\footnotesize] {completed phases};
                \draw[decorate, decoration={brace, amplitude=12pt}] (96, 0.5) -- (128, 0.5) node[midway, above, yshift=15pt, align=center, font=\footnotesize] {analysis after at least\\half of final phase};

                \foreach \i/\l in {8/\alpha_{T-2}, 16/\alpha_{T-1}, 32/\alpha=2^T, 64/\alpha_{T+1}, 96/3\cdot2^T} {
                        \draw[dashed] (\i+0.5, \i+1) -- (\i+0.5, \i+10) node[below, font=\footnotesize] {\(\l\)};
                    }
                \node at (3, 14) [font=\footnotesize] {\(\ddots\)};

                \raggedtriangle<lightblue>{32, 1}{32}[$\PhaseTriangle[upperright][T][1, \alpha]$]
                \raggedtriangle<lightblue>{32, 32}{32}[$\PhaseTriangle[upperright][T][\alpha, \alpha]$]
                \raggedtriangle*<lightblue>{64, 1}{32}[$\PhaseTriangle[lowerleft][T][1, 2\alpha]$]
                \raggedtriangle<lightblue>{64, 32}{32}[$\PhaseTriangle[upperright][T][\alpha, 2\alpha]$]
                \raggedtriangle*<lightblue>{64, 32}{32}[$\PhaseTriangle[lowerleft][T][\alpha, 2\alpha]$]
                \raggedtriangle*<lightblue>{96, 32}{32}[$\PhaseTriangle[lowerleft][T][\alpha, 3\alpha]$]
            \end{tikzpicture}
        }
    \end{center}
    \caption{
        The charging argument in the proof of \autoref{thm:scaling_upper_bound}.
        Phase \(T\) is the last completed phase, and we write~\(\alpha\) instead of~\(\alpha_T\) for brevity.
        On the left, a covering of all completed phases and half of the final phase.
        On the right, a covering of all completed phases as well as the entire final phase.
        This covering only works if the final phase is at least halfway done, since it uses the partial value from the final phase (marked in gray).
    }
    \label{fig:upper_bound}
\end{figure}

In this section we prove \autoref{thmt@@thmScalingUpperBound}.
A visual illustration of the proof is given in \autoref{fig:upper_bound} on page~\pageref{fig:upper_bound}.

By assuming that the optimum solution chooses the sequences in the order \(1, 2, \ldots, n\), we can understand the entries contributing to the optimum solution as an upper right triangle in the matrix representation of the instance.
We can cover this triangle with smaller triangles of size \(2^t\) for \(t\in\{0,1,\ldots\}\), and bound the value of the smaller triangles by the value that \Scaling generates in phase \(t\) (\autoref{lem:triangles_bounded}).
If we use at most seven triangles of each size, the value used for the covering is at most seven times the total value of \Scaling, proving the claim.

For the completed phases, we can use a covering with six triangles of each size.
We then distinguish two cases, depending on whether at least half of the final phase is completed or not.

If not, we can cover the remaining part using seven triangles of the final completed phase (blue in \autoref{fig:upper_bound}).

If the final phase is more than halfway completed, then we use two triangles of size \(2^{T+1}\) (gray), where~\(T\) is the last complete phase.
Since we use triangles of a size corresponding to a phase that was not yet completed, we cannot use~\autoref{lem:triangles_bounded}, but the value \Scaling generates in the first half of the final phase is at least a quarter of the total of that phase (\autoref{lem:partialPhaseValueLB}).
Therefore, we can cover \(7/4\) of the \(2\) triangles we need with the partial value (\autoref{lem:triangles_bounded}).
The remaining \(1/4\) can be covered by the seventh unused triangle from phase \(T\) (\autoref{lem:compare-phase-to-larger-triangle}).

For this entire section, let \(S\in\R*[n,n]\) be an instance of \PHDProblem and \SCALINGPerm the permutation that \Scaling produces for \(S\).

To relate the value of the triangles in our covering to the value of \SCALINGPerm, we formalize the value that \SCALINGPerm generates during a phase.
\begin{definition}
    We denote the value generated by \(\SCALINGPerm\) in phase \(t\) including sequences chosen earlier by
    \[
        \SCALINGPerm[t] \coloneqq \Tk[\omega_t][\SCALINGPerm] - \Tk[\omega_{t-1}][\SCALINGPerm]\,.
    \]
\end{definition}
By design, \(\SCALINGPerm[t]\) is an upper bound on the phase value of every permutation.
\begin{lemma}\label{lem:ALG_t_optimal}
    We have \(\PhaseValue[t][\pi] \le \SCALINGPerm[t]\) for every phase \(t\) and permutation~\(\pi\).
\end{lemma}
\begin{proof}
    We define the set \(I \coloneqq \{i\in[n]\mid\exists\,j<\alpha_t\text{ with } \SCALINGPerm(j) = i\}\) of indices that have been chosen by \Scaling in previous phases and split the value of \(\pi\) in phase \(t\) into two parts to obtain the claim:
    \[
        \PhaseValue[t][\pi]
        \overset{\text{Def}}{=} \sum_{i=\alpha_t}^{\omega_t}\sum_{j=i}^{\omega_t} S_{\pi(i)}(j)
        = \sum_{\substack{i=\alpha_t \\\pi(i)\in I}}^{\omega_t}\sum_{j=i}^{\omega_t} S_{\pi(i)}(j)
        + \sum_{\substack{i=\alpha_t    \\\pi(i)\notin I}}^{\omega_t}\sum_{j=i}^{\omega_t} S_{\pi(i)}(j)
        \le \sum_{i\in I} \sum_{j=\alpha_t}^{\omega_t} S_{i}(j)
        + \PhaseValue[t][\SCALINGPerm]
        \overset{\text{Def}}{=} \SCALINGPerm[t]\,.
    \]
    To obtain the inequality, we bound the first summand by adding terms, and the second by the fact that~\(\SCALINGPerm\) maximizes precisely this value.
\end{proof}
For our covering argument, we specifically need the triangles
\[
    \PhaseTriangle[upperright][t][a,b] \coloneqq \sum_{i=0}^{2^t-1} \sum_{j=i}^{2^t-1} S_{a+i}(b+j)
    \qquad\text{and}\qquad
    \PhaseTriangle[lowerleft][t][a,b] \coloneqq \sum_{i=0}^{2^t-1} \sum_{j=0}^{i} S_{a+i}(b+j)\,,
\]
which correspond to an upper-right and a lower left triangle in the submatrix of size \(2^t\times 2^t\) whose top left corner is in row~\(a\) and column~\(b\), respectively.
Their role is best illustrated by \autoref{fig:upper_bound}.
To simplify notation, we use the convention \(S_i(j) = 0\) whenever \(i>n\) or \(j>n\), so that these triangles are well-defined even if they extend beyond the boundaries of the matrix.

We can understand the first triangle above as a phase value of a suitable permutation, so that \autoref{lem:ALG_t_optimal} can be applied, as long as \(b\) is large enough.
\begin{lemma}
    \label{lem:triangles_bounded}
    For every phase \(t\in\N*\) and every \(a, b\in[n]\) it holds that
    \begin{enumerate}
        \item \(\PhaseTriangle[upperright][t][a,b] \le \SCALINGPerm[t]\) if \(b\ge\alpha_t\),
        \item \(\PhaseTriangle[lowerleft][t][a,b] \le \SCALINGPerm[t]\) if \(b\ge\alpha_{t+1}\).
    \end{enumerate}
\end{lemma}
\begin{proof}
    Let \(\pi\) be a permutation with \(\pi(i) = a+i\) for all \(i=\alpha_t, \ldots, \omega_t\).
    Using definitions and index shifts, we get
    \begin{align*}
        \PhaseTriangle[upperright][t][a,b]
        = \sum_{i=0}^{2^t-1} \sum_{j=i}^{2^t-1} S_{a+i}(b+j)
         & \overset{\text{decr.}}{\le} \sum_{i=0}^{2^t-1} \sum_{j=i}^{2^t-1} S_{a+i}(2^t+j)                \\
         & \overset{\hphantom{\text{decr.}}}{=} \sum_{i=2^t}^{2^{t+1}-1} \sum_{j=i}^{2^{t+1}-1} S_{a+i}(j)
        = \sum_{i=\alpha_t}^{\omega_t}\sum_{j=i}^{\omega_t} S_{\pi(i)}(j)
        = \PhaseValue[t][\pi]
        \overset{\text{Lem \ref{lem:ALG_t_optimal}}}{\le} \SCALINGPerm[t]\,.
    \end{align*}
    Analogously, by defining \(\pi\) with \(\pi(i) = a+2^{t+1}-1-i\) for all \(i=\alpha_t, \ldots, \omega_t\) one can show that
    \[
        \PhaseTriangle[lowerright][t][a,b]
        \coloneqq \sum_{i=0}^{2^t-1} \sum_{j=i}^{2^t-1} S_{a+2^t-1-i}(b + j)
        \le \SCALINGPerm[t]
    \]
    if \(b\ge\alpha_t\).
    The second claim then follows from this, as we have that
    \begin{align*}
        \PhaseTriangle[lowerleft][t][a,b]
        \overset{\text{Def}}{=} \sum_{i=0}^{2^t-1} \sum_{j=0}^{i} S_{a+i}(b+j)
         & \overset{\text{decr.}}{\le} \sum_{i=0}^{2^t-1} (i+1) S_{a+i}(b)                              \\
         & \overset{\phantom{\text{decr.}}}{=} \sum_{i=0}^{2^t-1} (2^t-i) S_{a+2^t-1-i}(b)              \\
         & \overset{\text{decr.}}{\le} \sum_{i=0}^{2^t-1} \sum_{j=i}^{2^t-1} S_{a+2^t-1-i}(b - 2^t + j)
        \overset{\text{Def}}{=} \PhaseTriangle[lowerright][t][a,b-2^t],
    \end{align*}
    and because \(b-2^t\ge\alpha_t\) if \(b\ge\alpha_{t+1}\).
\end{proof}
For the second case in the proof of \autoref{thm:scaling_upper_bound}, we need to bound the value of triangles that correspond to phases that are not completed.
The following result intuitively states that the value of a prefix of an optimum solution is at least proportional to the number of contributing matrix entries.
\begin{lemma}\label{lem:partialPhaseValueLB}
    For an optimum permutation \(\OPTk[n]\) and every \(k\in[n]\), it holds that
    \[
        \Tk[k][\OPTk[n]] \ge \frac{\Tnum(k)}{\Tnum(n)} \cdot \Tk[n][\OPTk[n]]\,.
    \]
\end{lemma}
\begin{proof}
    For convenience, we rescale the matrix so that \(\Tk[n][\OPTk[n]] = 1\).
    We perform an induction on \(k\) starting with \(k=n\), for which both sides are identical.
    Assume now that \(\Tk[k][\OPTk[n]] \ge \frac{\Tnum(k)}{\Tnum(n)},\) or equivalently that
    \begin{equation}
        \label{eq:IH}\tag{IH}
        \Tk[n][\OPTk[n]] - \Tk[k][\OPTk[n]]
        \le 1 - \frac{\Tnum(k)}{\Tnum(n)}\,.
    \end{equation}
    Observe first that, since the rows of \(S\) are decreasing, for every permutation \(\pi\) it holds that
    \begin{equation}\label{eq:rows_decreasing}
        \Tk[k][\pi]
        \overset{\text{Def}}{=} \sum_{i=1}^k\sum_{j=i}^{k} S_{\pi(i)}(j)
        \overset{\text{decr.}}{\ge} \sum_{i=1}^k\sum_{j=i}^{k} S_{\pi(i)}(k)
        = \sum_{i=1}^k(k - i + 1)\cdot S_{\pi(i)}(k)\,.
    \end{equation}
    For every \(t\in[k]\) we define the permutation \(\pi_t = (\OPTk[n](t), \OPTk[n](t + 1), \ldots, \OPTk[n](k), \OPTk[n](1), \ldots, \OPTk[n](t-1))\) and observe that
    \begin{equation}
        \label{eq:pi_t}
        \sum_{i=1}^{k}(k - i + 1) \cdot S_{\pi_t(i)}(k) + \Tk[n][\OPTk[n]] - \Tk[k][\OPTk[n]]
        \overset{\eqref{eq:rows_decreasing}}{\le} \Tk[k][\pi_t] + \Tk[n][\OPTk[n]] - \Tk[k][\OPTk[n]] \,.
    \end{equation}
    Because the concatenation \(\pi_t \oplus (\OPTk[n](k+1), \ldots, \OPTk[n](n))\) is a permutation of \([n]\), it also holds that
    \[
        \Tk[k][\pi_t] + \Tk[n][\OPTk[n]] - \Tk[k][\OPTk[n]]
        \overset{\text{Def}}{=} \Tk[n][\pi_t \oplus (\OPTk[n](k+1), \ldots, \OPTk[n](n))]
        \overset{\text{optimality}}{\le} \Tk[n][\OPTk[n]] = 1\,.
    \]
    Together with \eqref{eq:pi_t} this gives
    \begin{equation}\label{eq:pi_t_final}
        \sum_{i=1}^{k}(k - i + 1) \cdot S_{\pi_t(i)}(k) + \Tk[n][\OPTk[n]] - \Tk[k][\OPTk[n]]
        \le 1\,.
    \end{equation}
    Consider the term \(S_{\OPTk[n](i)}(k)\) for one specific \(i\in[k]\).
    It appears in \eqref{eq:pi_t_final} exactly once for every \(t\in[k]\), each time with a different factor, because \(\OPTk[n](i)\) appears in each \(\pi_t\) at a different position.
    If we sum up \eqref{eq:pi_t_final} for all \(t\in[k]\), the term \(S_{\OPTk[n](i)}(k)\) thus appears once with each factor \(1, 2, \ldots, k\), i.e., \(\Tnum(k)\) times in total, so we get
    \[
        \sum_{t=1}^k\left(\sum_{i=1}^{k}(k - i + 1) \cdot S_{\pi_t(i)}(k) + \Tk[n][\OPTk[n]] - \Tk[k][\OPTk[n]]\right)
        = \Tnum(k)\sum_{i=1}^{k}S_{\OPTk[n](i)}(k) + k\cdot\left(\Tk[n][\OPTk[n]] - \Tk[k][\OPTk[n]]\right)
        \overset{\eqref{eq:pi_t_final}}{\le} k\,,
    \]
    or equivalently
    \begin{equation}\label{eq:sum_pi_t_final}
        \frac{k+1}{2}\sum_{i=1}^{k}S_{\OPTk[n](i)}(k) + \Tk[n][\OPTk[n]] - \Tk[k][\OPTk[n]]
        \le 1\,.
    \end{equation}
    We add \eqref{eq:IH} to this \(\frac{k-1}{2}\) times so that all summands on the left have the same factor.
    Then, using elementary algebra on both sides, we get
    \maxwidth{\eqref{eq:sum_pi_t_final}, \eqref{eq:IH}}
    \begin{align*}
        \frac{k+1}{2}\underbrace{\left(\Tk[n][\OPTk[n]] - \Tk[k-1][\OPTk[n]]\right)}_{\text{value in steps }k,\ldots,n}
         & \widesign{=} \frac{k+1}{2}\bigg(\underbrace{\sum_{i=1}^{k}S_{\OPTk[n](i)}(k)}_{\text{value in step }k} + \underbrace{\Tk[n][\OPTk[n]] - \Tk[k][\OPTk[n]]\vphantom{\sum_{i}}}_{\text{value in steps }k+1,\ldots,n}\bigg) \\
         & \widesign[\eqref{eq:sum_pi_t_final}, \eqref{eq:IH}]{\le} 1 + \frac{k-1}{2}\cdot\left(1 - \frac{\Tnum(k)}{\Tnum(n)}\right)
        = \frac{k+1}{2}\left(1 - \frac{\Tnum(k-1)}{\Tnum(n)}\right)\,,
    \end{align*}
    which is \eqref{eq:IH} for \(k-1\) and thus concludes the proof.
\end{proof}
We apply this lemma to derive two more bounds on the value of \Scaling.
First, by bounding a triangle of larger size by \SCALINGPerm[t].
\begin{lemma}\label{lem:compare-phase-to-larger-triangle}
    For every phase \(t\in\N*\) it holds that \(\frac14\PhaseTriangle[upperright][t+1][2^{t+1}, 2^{t+1}] \le \SCALINGPerm[t]\).
\end{lemma}
\begin{proof}
    We reorder the rows of the matrix so that \(\PhaseTriangle[upperright][t+1][2^{t+1}, 2^{t+1}] = \max_\pi \PhaseValue[t+1][\pi]\), i.e., the optimal phase value in phase \(t+1\) is attained by the identity permutation.
    This is without loss of generality, because it only increases the value \(\PhaseTriangle[upperright][t+1][2^{t+1}, 2^{t+1}]\) we aim to give an upper bound for.
    This way, we can apply \autoref{lem:partialPhaseValueLB} directly to get
    \[
        \frac14\PhaseTriangle[upperright][t+1][2^{t+1}, 2^{t+1}]
        \overset{\text{Lem}~\ref{lem:partialPhaseValueLB}}{\le} \PhaseTriangle[upperright][t][2^{t+1}, 2^{t+1}]
        \overset{\text{Lem~\ref{lem:ALG_t_optimal}}}{\le} \SCALINGPerm[t]\,.\qedhere
    \]
\end{proof}
Note that this bound holds regardless of the ordering of the input matrix but we only need this special case.
Second, we give a bound on the value generated by \SCALINGPerm in the incomplete phase.
\begin{lemma}\label{lem:ComparePartialValueToLargerTriangle}
    For every phase \(t\in\N*\) it holds that \(\frac 1 4\SCALINGPerm[t+1] \le \Tk[\omega_t+2^t][\SCALINGPerm] - \Tk[\omega_t][\SCALINGPerm]\).
\end{lemma}
\begin{proof}
    Let \(k \coloneqq \omega_t + 2^t\).
    We split the value into sequences chosen in phase \(t+1\) and sequences chosen earlier:
    \newcommand{\Vnew}{V_{\mathrm{new}}}
    \newcommand{\Vold}{V_{\mathrm{old}}}
    \[
        \Tk[k][\SCALINGPerm] - \Tk[\omega_t][\SCALINGPerm]
        = \sum_{i=1}^{k}\sum_{j=i}^k S_{\SCALINGPerm(i)}(j) - \sum_{i=1}^{\omega_t}\sum_{j=i}^{\omega_t} S_{\SCALINGPerm(i)}(j)
        = \underbrace{\sum_{i=\alpha_{t+1}}^{k}\sum_{j=i}^k S_{\SCALINGPerm(i)}(j)}_{\eqqcolon \Vnew} + \underbrace{\sum_{i=1}^{\omega_t}\sum_{j=\alpha_{t+1}}^k S_{\SCALINGPerm(i)}(j)}_{\eqqcolon\Vold}.
    \]
    As \(\Vnew\) is the value generated by new sequences in phase \(t+1\), we can apply \autoref{lem:partialPhaseValueLB}, and since \(2^t\) steps of that phase have been completed by step~\(k\), we obtain
    \begin{equation}\label{eq:lower_bound_of_partial_value}
        \Vnew
        \overset{\text{Lem}~\ref{lem:partialPhaseValueLB}}{\geq} \frac{\Tnum(2^t)}{\Tnum(2^{t+1})} \cdot \PhaseValue[t+1][\SCALINGPerm]
        \ge \frac{1}{4} \cdot \PhaseValue[t+1][\SCALINGPerm]\,.
    \end{equation}
    For the sequences chosen in earlier phases, it is easy to see that, since the sequences are decreasing and at least half of phase \(t+1\) is completed, \Scaling collects at least half of the total value for phase \(t+1\):
    \begin{equation}
        \label{eq:lower_bound_of_previous_sequences}
        2\Vold
        \overset{\text{decr.}}{\geq} \sum_{i=1}^{\omega_t}\sum_{j=\alpha_{t+1}}^{k} S_{\SCALINGPerm(i)}(j) + \sum_{i=1}^{\omega_t}\sum_{j=\alpha_{t+1}}^{k} S_{\SCALINGPerm(i)}(j+2^{t})
        \overset{k = \omega_t+2^t}{\ge} \sum_{i=1}^{\omega_t}\sum_{j=\alpha_{t+1}}^{\omega_{t+1}} S_{\SCALINGPerm(i)}(j)\,.
    \end{equation}
    Finally, we can combine these bounds to find a lower bound on the value gained in the final incomplete phase:
    \[
        \Tk[k][\SCALINGPerm]-\Tk[\omega_t][\SCALINGPerm]
        \overset{\text{Def.}}{=} \Vnew + \Vold
        \overset{\eqref{eq:lower_bound_of_partial_value},\eqref{eq:lower_bound_of_previous_sequences}}{\geq} \frac 1 4 \cdot \left(\PhaseValue[t+1][\SCALINGPerm]+\sum_{i=1}^{\omega_t}\sum_{j=\alpha_{t+1}}^{\omega_{t+1}} S_{\SCALINGPerm(i)}(j)\right)
        \overset{\text{Def.}}{=}\frac 1 4 \cdot \SCALINGPerm[t+1]\,.\qedhere
    \]
\end{proof}
With these results at hand, we can now give an upper bound on the competitive ratio of \Scaling.

\thmScalingUpperBound*
\begin{proof}[Proof of \autoref{thm:scaling_upper_bound}.]
    The \(\argmax\) that \Scaling computes in phase \(t\) can be expressed as finding an optimal permutation \(\OPTk[2^t]\) of the matrix \(S'\) obtained by removing from \(S\) all rows corresponding to sequences chosen in previous phases and all steps before the start of phase \(t\).
    This optimal solution is then appended to \SCALINGPerm.
    This can be implemented in polynomial time by \autoref{prop:offline_in_polytime} and happens logarithmically often, so \Scaling runs in polynomial time.
    Next, we show that \(\SCALINGPerm\) is \(7\)-competitive.

    Let \(S\in\R*[n,n]\) be an instance of \PHDProblem and \(k\in[n]\) be fixed.
    By definition, we need to prove that \(7\cdot \Tk[k][\SCALINGPerm]\geq \Tk[k][\OPTk[k]]\).

    Let \(T \coloneqq \lfloor\log_2 k\rfloor - 1\) so that phase \(T\) is the last completed phase (note that, since \(\SCALINGPerm(1) = \OPTk[1](1)\), the statement is trivial for \(k=1\), so we can assume that \(T\ge0\)).
    We reorder the rows of \(S\) so that the optimum permutation is \(\OPTk[k] = (1, 2, \ldots, k)\).

    To bound the value of \(\OPTk[k]\) accumulated up to phase \(T\) in terms of \(\SCALINGPerm[t]\), we define
    \[
        \mathcal C_t
        \coloneqq \PhaseTriangle[upperright][t][1,2^t]
        + \PhaseTriangle[upperright][t][2^t,2^t]
        + \PhaseTriangle[lowerleft][t][1,2^{t+1}]
        + \PhaseTriangle[upperright][t][2^t,2^{t+1}]
        + \PhaseTriangle[lowerleft][t][2^t,2^{t+1}]
        + \PhaseTriangle[lowerleft][t][2^t,3\cdot 2^t]
        \overset{\text{Lem}~\ref{lem:triangles_bounded}}{\le} 6\cdot\SCALINGPerm[t]
    \]
    and observe that
    \begin{equation}\label{eq:covering_completed_phases}
        \Tk[\omega_T][\OPTk[k]]
        \le \sum_{t=0}^{T-1}\mathcal C_t + \PhaseTriangle[upperright][T][1,2^T] + \PhaseTriangle[upperright][T][2^T,2^T]
        \overset{\text{Lem~\ref{lem:triangles_bounded}}}{\le} \sum_{t=0}^{T-1}6\cdot\SCALINGPerm[t] + 2\cdot\SCALINGPerm[T]\,.
    \end{equation}
    For the first inequality, one needs to check that all entries of the matrix that appear on the left also appear on the right.
    We refer to \autoref{fig:upper_bound}, where one can see that the entire triangle is covered as claimed.

    It remains to bound the value gained by \(\OPTk[k]\) during the final partially completed phase, i.e., for the steps~\(\alpha_{T+1}, \ldots, k\).
    We distinguish two cases based on whether the final phase is at least halfway completed.
    \paragraph*{Case 1: \(k \le \omega_T + 2^T\).}
    We can bound the remaining value of \(\OPTk[k]\) with
    \begin{equation}
        \label{eq:final_phase_covering_case1_alg_t}
        \maxwidth{\text{Lem}~\ref{lem:triangles_bounded}}
        \begin{aligned}
             & \Tk[\omega_T+2^T][\OPTk[k]] - \Tk[\omega_T][\OPTk[k]]                                  \\
             & \qquad \widesign{\le} \PhaseTriangle[upperright][T][1, 2^{T+1}]
            + \PhaseTriangle[lowerleft][T][1, 2^{T+1}]
            + \PhaseTriangle[upperright][T][2^T, 2^{T+1}]
            + \PhaseTriangle[lowerleft][T][2^T, 2^{T+1}]
            + \PhaseTriangle[upperright][T][2^{T+1}, 2^{T+1}]                                         \\
             & \qquad \widesign[\text{Lem}~\ref{lem:triangles_bounded}]{\le} 5\cdot\SCALINGPerm[T]\,.
        \end{aligned}
    \end{equation}
    Using that \(\Tk[\omega_T][\SCALINGPerm] =\sum_{t=0}^T \SCALINGPerm[t]\) by definition, we can bound the total value of \(\OPTk[k]\) by
    \[
        \Tk[k][\OPTk[k]]
        \overset{k \le \omega_T+2^T}{\le} \Tk[\omega_T+2^T][\OPTk[k]]
        \overset{\eqref{eq:covering_completed_phases},\eqref{eq:final_phase_covering_case1_alg_t}}{\le} \sum_{t=0}^{T-1}6\SCALINGPerm[t] + 7\SCALINGPerm[T]
        \le 7\cdot \Tk[\omega_T][\SCALINGPerm]
        \le 7\cdot\Tk[k][\SCALINGPerm]\,,
    \]
    proving that \Scaling is \(7\)-competitive in this case.
    \paragraph*{Case 2: \(k > \omega_{T} + 2^T\).}
    By applying \autoref{lem:triangles_bounded} to the first five terms and \(\tfrac34\) of the sixth we get
    \begin{equation}
        \label{eq:final_phase_covering_case2_alg_t}
        \maxwidth{\text{Lem}~\ref{lem:triangles_bounded}}
        \begin{aligned}
            \Tk[k][\OPTk[k]] - \Tk[\omega_T][\OPTk[k]]
             & \widesign{\leq}
            \PhaseTriangle[lowerleft][T][1, 2^{T+1}]
            + \PhaseTriangle[upperright][T][2^T, 2^{T+1}]
            + \PhaseTriangle[lowerleft][T][2^T, 2^{T+1}]
            \\&\hspace{3em}+
            \PhaseTriangle[lowerleft][T][2^T, 3\cdot 2^T]
            + \PhaseTriangle[upperright][T+1][1, 2^{T+1}]
            + \PhaseTriangle[upperright][T+1][2^{T+1}, 2^{T+1}]
            \\
             & \widesign[\text{Lem}~\ref{lem:triangles_bounded}]{\leq}
            4\SCALINGPerm[T]
            + \frac{7}{4}\SCALINGPerm[T+1]
            + \frac{1}{4}\PhaseTriangle[upperright][T+1][2^{T+1}, 2^{T+1}]\,.
        \end{aligned}
    \end{equation}
    As phase \(T+1\) is not completed, \SCALINGPerm does not necessarily generate the value \SCALINGPerm[T+1] by step \(k\).
    However, using \autoref{lem:compare-phase-to-larger-triangle} and \autoref{lem:ComparePartialValueToLargerTriangle} we can bound
    \begin{equation}\label{eq:final_phase_covering_case2_alg_t_continued}
        \maxwidth{\text{Lem 11}}
        \begin{aligned}
            4\SCALINGPerm[T]
            + \frac{7}{4}\SCALINGPerm[T+1]
            + \frac{1}{4}\PhaseTriangle[upperright][T+1][2^{T+1}, 2^{T+1}]
             & \widesign[\text{Lem}~\ref{lem:compare-phase-to-larger-triangle}]{\leq}
            5\SCALINGPerm[T]
            + \frac{7}{4}\SCALINGPerm[T+1]                                                \\
             & \widesign[\text{Lem}~\ref{lem:ComparePartialValueToLargerTriangle}]{\leq}
            5\SCALINGPerm[T]
            + 7\left(\Tk[\omega_T+2^T][\SCALINGPerm] - \Tk[\omega_T][\SCALINGPerm]\right) \\
             & \widesign{\leq}
            5\SCALINGPerm[T]
            + 7\left(\Tk[k][\SCALINGPerm] - \Tk[\omega_T][\SCALINGPerm]\right)\,,
        \end{aligned}
    \end{equation}
    giving
    \[
        \Tk[k][\OPTk[k]]
        \overset{\eqref{eq:covering_completed_phases},\eqref{eq:final_phase_covering_case2_alg_t},\eqref{eq:final_phase_covering_case2_alg_t_continued}}{\le} \underbrace{\sum_{t=0}^{T-1} 6\SCALINGPerm[t] + 7 \SCALINGPerm[T]}_{\le 7\Tk[\omega_{T}][\SCALINGPerm]} + 7\left(\Tk[k][\SCALINGPerm] - \Tk[\omega_T][\SCALINGPerm]\right)
        \le 7\Tk[k][\SCALINGPerm]\,. \qedhere
    \]
\end{proof}

\subsection{Lower Bound for \texorpdfstring{\Scaling}{Scaling}}\label{sec:scaling_lower_bound}
\begin{figure}[t]
    \centering
    \begin{subfigure}[t]{0.53\textwidth}
        \begin{tikzpicture}[
                x=3mm,
                y=3mm,
                mybrace/.style={
                        semithick,
                        decorate,
                        decoration={brace, amplitude=4pt},
                    },
                mybracerev/.style={
                        mybrace,
                        decoration={mirror},
                    }
            ]
            \draw[thick, fill=lightblue] (0, 0) rectangle (1, 1);
            \draw[thick, fill=lightgray] (0, 1) rectangle (3, 3);
            \raggedtriangle<lightblue>{1,1}{2}
            \draw[thick, fill=lightgray] (0, 3) rectangle (7, 7);
            \raggedtriangle<lightblue>{3,3}{4}

            \draw[thick, fill=lightgray!50] (0, 7) rectangle (15, 10);
            \raggedtriangle<lightblue!50>{7, 7}{3}

            \draw[thick, fill=lightgray] (0, 10) rectangle (10, 20);
            \raggedtriangle<red>{0,10}{10}
            \node[text=red!40!black] at (5, 12) {\OPT};

            \draw[dashed] (1, 0) -- (1, 20);
            \draw[dashed] (3, 0) -- (3, 20);
            \draw[dashed] (7, 0) -- (7, 20);
            \draw[dashed] (15, 0) -- (15, 20);

            \draw[mybracerev] (0, 0) -- (7, 0) node[midway, below=3pt,align=center] {complete\\phases};
            \draw[mybracerev] (7, 0) -- (15, 0) node[midway, below=3pt,align=center] {incomplete\\phase};

            \draw[mybracerev] (10, 22.1) -- (0, 22.1) node[midway, above=3pt] {\(p\)};
            \draw[mybracerev] (7, 20.1) -- (0, 20.1) node[midway, above=3pt] {\(\omega_m\)};
            \draw[mybracerev] (10, 20.1) -- (7, 20.1) node[midway, above=3pt] {\(k\)};
            \draw[mybracerev] (15.1, 7) -- (15.1, 10) node[midway, right=3pt] {\(k\)};

            \draw[mybracerev] (-.1, 20) -- (-.1, 10) node[midway, left=3pt] {\(\mathds 1_{\le p}\)};
            \draw[mybracerev] (-.1, 10) -- (-.1, 7) node[midway, left=3pt] {\(y\cdot\mathds 1_{\le\omega_{m+1}}\)};
            \draw[mybracerev] (-.1, 7) -- (-.1, 3) node[midway, left=3pt] {\(\mathds 1_{\le\omega_{m}}\)};
            \node at (-1.8, 2.8) {\(\vdots\)};
            \node at (-1.8, 0.3) {\(\mathds 1_{\le\omega_{0}}\)};

            \draw (1.2, 0.6) -- (11,3) -- (3.2, 2) -- (11,3) -- (7.2, 4) -- (11,3) -- (9, 6.8);
            \node[fill=white, text=lightblue!80!black] at (12, 3) {\Scaling};
        \end{tikzpicture}
        \caption{
            The lower bound instance of \autoref{prop:scaling_lower_bound}.
            As \Scaling does not look beyond the current phase, its chosen sequences may lose their value immediately after the phase ends.
            The sequences in the final phase can be of lower value, as the sequences \(\mathds 1_{\le p}\) they are compared to turn zero before the phase ends.
        }
        \label{fig:scaling_lower_bound_instance}
    \end{subfigure}
    \hfill
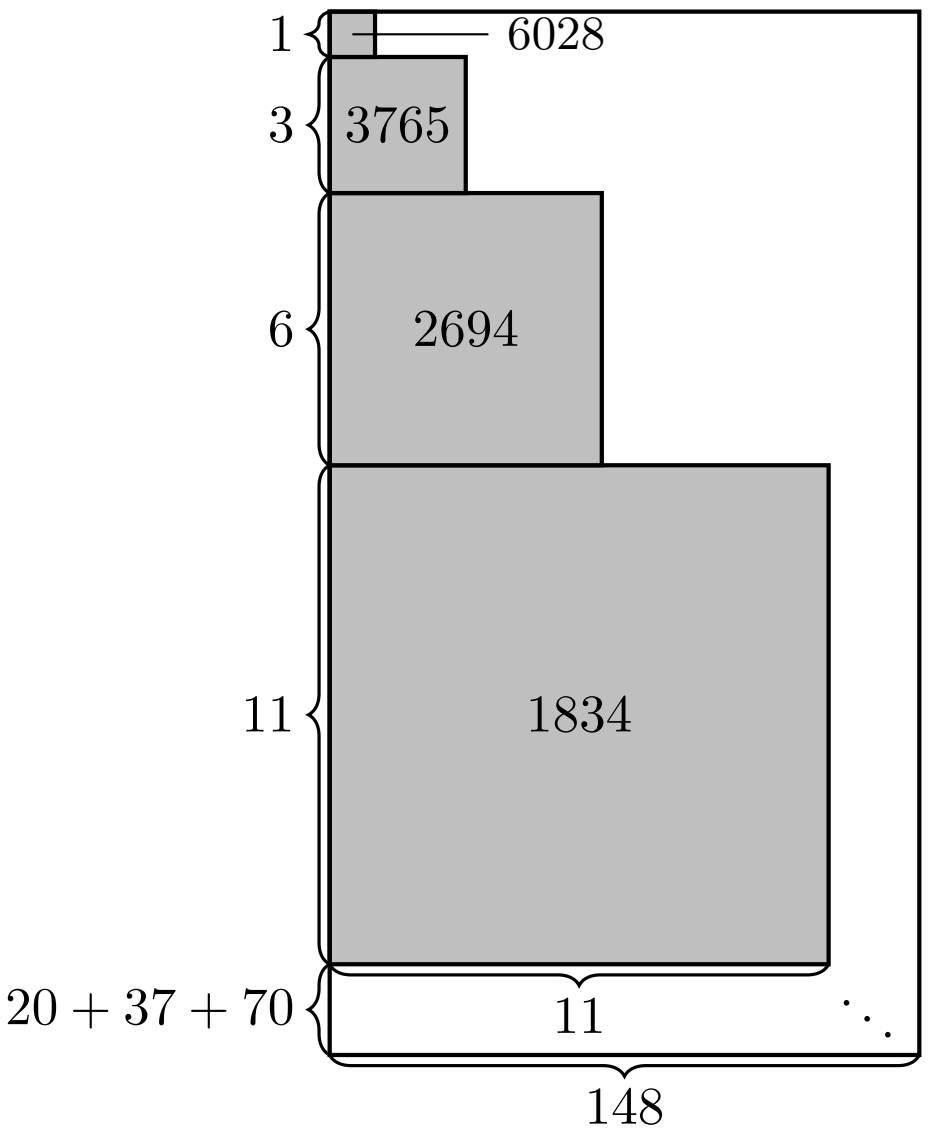
    \begin{subfigure}[t]{0.4\textwidth}
        \begin{tikzpicture}[
                x=3mm,
                y=3mm,
                mybrace/.style={
                        semithick,
                        decorate,
                        decoration={brace, amplitude=4pt},
                    },
                mybracerev/.style={
                        mybrace,
                        decoration={mirror},
                    }
            ]
            \def\l{13} 

            \foreach \s/\y in {
                    11/0, 6/11, 3/17, 1/20
                }{
                    \draw[thick, fill=lightgray] (0, \y) rectangle (\s, \y + \s);
                }

            \draw (0.5, 20.5) -- +(3, 0) node[right, font=\small] {\(6028\)};
            \node at (1.5, 18.5) {\(3765\)};
            \node at (3, 14) {\(2694\)};
            \node at (5.5, 5.5) {\(1834\)};

            \foreach \a/\b/\s in {
                    -2/0/20+37+70, 0/11/11, 11/17/6, 17/20/3, 20/21/1
                }{
                    \draw[mybrace] (0, \a) -- (0, \b) node[midway, left=3pt] {\(\s\)};
                }

            \draw[mybracerev] (0, 0) -- (11, 0) node[midway, below=3pt] {\(11\)};
            \draw[mybracerev] (0, -2) -- (\l, -2) node[midway, below=3pt] {\(148\)};

            \node at (11.85, -0.85) {\(\ddots\)};
            \draw[thick] (0, -2) rectangle (\l, 21);
        \end{tikzpicture}
        \caption{
            An instance on which no incremental algorithm can achieve a competitive ratio of \(8/5\).
            The omitted blocks have sizes of \(20\), \(37\), and \(70\), and contain the values \(1290\), \(910\), and \(650\).
            The region outside of blocks is zero.
        }
        \label{fig:general_lower_bound}
    \end{subfigure}
    \caption{Instances that give lower bounds on the competitive ratios of \Scaling and \PHDProblem.}
    \label{fig:lower_bounds}
\end{figure}
In this section, we give an input instance for \PHDProblem on which \Scaling has a competitive ratio of at least~\(4.954\), proving \autoref{prop:scaling_lower_bound}.

Throughout the section, we assume adversarial tie breaking, which could be achieved by using small perturbations in the input.

We construct lower bound instances consisting of \(m+1\) complete phases \(0, 1, \ldots, m\)  and \(k\) additional steps which form an incomplete phase, for a total of \(p\coloneqq 2^{m+1}-1+k\) steps.
The precise value of \(k\) will be determined later.
We denote by \(\OPTk\) a specific permutation which we use to bound the value of the optimum solution \(\OPTk[p]\) from below.

We present \Scaling with multiple rows which are identical for the current phase.
Some of the rows lose their value after the end of the phase.
Using the tie breaking, \Scaling chooses the rows that lose their value, while \OPTk may pick the sequences that do not, therefore generating additional value after the phase has ended.
More formally, let \(\mathds 1_{\leq t}\) be the sequence defined by
\[
    \mathds 1_{\leq t}(j)
    = \begin{cases}
        1 & \text{if } j \le t, \\
        0 & \text{otherwise}.
    \end{cases}
\]
The instance contains \(p\) copies of \(\mathds1_{\leq p}\) (the sequences that \OPTk will pick) and an additional \(2^t\) copies \(s_t^{(\ell)}\) of~\(\mathds1_{\leq 2^{t+1}-1}\) for every complete phase~\(t \in \{0,\ldots m\}\) (the sequences that \Scaling will pick).

It remains to consider the final \(k\) steps.
Here, we make use of the fact that the sequences \(\mathds1_{\leq p}\) that~\OPTk chooses, lose their value before phase \(m+1\) ends.
Since \Scaling considers the value generated by its chosen sequences for the entire phase, it prefers sequences of lower value that keep their value for longer.
We therefore add additional constant sequences of lower value that \Scaling prefers over the sequences~\(\mathds1_{\leq p}\).

More precisely, we add sequences \(s_{m+1}^{(\ell)}\) (\(\ell \in [k]\)) for \Scaling to choose in the final \(k\) steps.
Each of these is constant with value \(y\) even beyond step \(p\).
We choose the value \(y\) to be just large enough that \Scaling prefers the sequence \(s_{m+1}^{(\ell)}\) over \(\mathds1_{\leq p}\), which, as we show below, happens for \(y \coloneqq \tfrac{k}{2^{m+1}}\).

The resulting instance is visualized in \autoref{fig:scaling_lower_bound_instance}.
The rest of this section is dedicated to analyzing the value gained by \Scaling and \OPTk on this instance, which allows us to determine the value of \(k\) that gives the desired lower bound on the competitive ratio of \Scaling.

First, we prove an upper bound on the value of \Scaling.
To this end, we compute that value of \Scaling in the first~\(m+1\) complete phases, using the fact that \Scaling picks sequences of constant value~\(1\) that lose their value after the end of their respective phases.

\begin{lemma}
    \label{lem:alg-complete-phases}
    The value gained by \Scaling in the \(m+1\) complete phases is
    \[
        \Tk[2^{m+1}-1][\SCALINGPerm]=\frac{(2^{m+1}+4)(2^{m+1}-1)}{6}\,.
    \]
\end{lemma}
\begin{proof}
    Since all \(s_j^{(\ell)}\) with \(j\ge t\) are identical in phase \(t\in[m]\), we can assume that \Scaling collects \(s_t^{(\ell)}\) in step \(\ell\) of phase \(t\).
    Thus, the only sequences contributing to the value in phase \(t\) are the \(s_t^{(\ell)}\), which gives us
    \[
        \SCALINGPerm[t]
        = \sum_{\ell=1}^{2^t}\sum_{j=\ell}^{2^t}s_t^{(\ell)}(2^t + j - 1)
        = \sum_{\ell=1}^{2^t}\sum_{j=\ell}^{2^t} 1
        = \Tnum(2^t)\,.
    \]
    By summing the phase values, we get
    \[
        \Tk[2^{m+1}-1][\SCALINGPerm]
        = \sum_{t=0}^m \SCALINGPerm[t]
        = \sum_{t=0}^m \Tnum(2^t)
        = \sum_{t=0}^m \frac{2^t(2^t+1)}{2}
        = \frac{(2^{m+1}+4)(2^{m+1}-1)}{6}\,.\qedhere
    \]
\end{proof}
Next, we compute the value of \Scaling for the remaining~\(k\) steps of the input instance.
To this end, we first observe in which order \Scaling picks the remaining sequences and then compute the resulting objective value.
\begin{lemma}
    \label{lem:final-phase-scaling-choice}
    In phase \(m+1\), \Scaling chooses the sequences \(s_{m+1}^{(\ell)}\) in order \(\ell = 1, \ldots, k\).
\end{lemma}
\begin{proof}
    Note first that, since \(y\leq 1\), \Scaling does not pick the sequences \(s_{m+1}^{(\ell)}\) before the final phase.
    It remains to show that \Scaling chooses \(\smash{s_{m+1}^{(\ell)}}\) over the remaining sequences \(\mathds1_{\leq p}\).

    Picking the former is beneficial for the time horizon \(2^{m+1}\) as long as the contribution is greater than the contribution of \(\mathds 1_{\le p}\) in that time horizon.
    The contributions are \(2^{m+1}\cdot y\) and \(k\), respectively, which means we must have \(y \geq \tfrac{k}{2^{m+1}}\), which we do by definition of \(y\).
    In the following steps, the contribution of~\(\mathds 1_{\le p}\) decreases by \(1\) per step, while the contribution of~\(\smash{s_{m+1}^{(\ell)}}\) decreases by \(y \le 1\), so the same argument applies.
\end{proof}

Using this lemma, we derive an upper bound on the value of \Scaling for the final~\(k\) steps.
\begin{lemma}
    \label{lem:alg-incomplete-phase}
    In the final \(k\) steps, \Scaling gains at most value
    \[
        \Tk[2^{m+1}-1+k][\SCALINGPerm] - \Tk[2^{m+1}-1][\SCALINGPerm]
        = \frac{k^2(k+1)}{2^{m+2}}\,.
    \]
\end{lemma}
\begin{proof}
    As shown in \autoref{lem:final-phase-scaling-choice}, \Scaling chooses the sequences \(s_{m+1}^{(\ell)}\), and no other sequences contribute to its value.
    We therefore obtain
    \[
        \Tk[2^{m+1}-1+k][\SCALINGPerm] - \Tk[2^{m+1}-1][\SCALINGPerm]
        = \sum_{\ell=1}^k (k - \ell + 1) \cdot y
        = y\cdot\sum_{\ell=1}^k \ell
        = \frac{k}{2^{m+1}}\cdot\frac{k(k+1)}{2}
        = \frac{k^2(k+1)}{2^{m+2}} \,. \qedhere
    \]
\end{proof}

To prove a lower bound on the competitive ratio of \Scaling, we next compute the value of the permutation \(\OPTk\), which chooses the \(p\) copies of \(\mathds1_{\le p}\).
\begin{lemma}
    \label{lem:opt-lb-value}
    The value collected by \(\OPTk\) after \(p\) steps is
    \[
        \Tk[p][\OPTk]
        \ge \Tnum(2^{m+1}-1) + k\cdot \left(2^{m+1} + \frac{k}{2} - \frac{1}{2}\right)\,.
    \]
\end{lemma}
\begin{proof}
    The value of \(\OPTk\) collected in the first \(2^{m+1} - 1\) steps is \(\Tk[2^{m+1}-1][\OPTk] = \Tnum(2^{m+1}-1)\).
    For the final~\(k\) steps, we partition the gain of \(\OPTk\) into the value from sequences chosen in the \(2^{m+1}-1\) previous steps and the value from sequences chosen in the final~\(k\) steps:
    \[
        \Tk[p][\OPTk] - \Tk[2^{m+1}-1][\OPTk]
        = \overbrace{\vphantom{\sum_{\ell=1}^{k}}k\cdot (2^{m+1}-1)}^{\substack{\text{sequences} \\\text{chosen earlier}}} + \overbrace{\sum_{\ell=1}^k (k-\ell+1) \cdot 1}^{\substack{\text{sequences from }\\\text{last }k\text{ steps}}}
        = k\cdot \left(2^{m+1} + \frac{k}{2} - \frac{1}{2}\right)\,.
    \]
    The claim follows by summing the two values.
\end{proof}

Using these bounds, we can finally prove \autoref{prop:scaling_lower_bound}.

\begin{proof}[Proof of \autoref{prop:scaling_lower_bound}]
    We set \(x\coloneqq\frac{k}{2^{m+1}}\) so that  the competitive ratio in the last step, considered as a function of \(0<x<1\), is
    \maxwidth{\text{Lem}~\ref{lem:alg-complete-phases},\ref{lem:alg-incomplete-phase},\ref{lem:opt-lb-value}}
    \[
        \begin{aligned}
            \rho_m(x)
            \coloneqq \frac{\Tk[p][\OPTk]}{\Tk[p][\SCALINGPerm[]]}
             & \widesign{\ge} \frac{\Tk[p][\OPTk]}{\Tk[p][\SCALINGPerm]}                                                              \\
             & \widesign[\text{Lem}~\ref{lem:alg-complete-phases},\ref{lem:alg-incomplete-phase},\ref{lem:opt-lb-value}]{\geq} \frac{
                \frac{(2^{m+1}-1)2^{m+1}}{2} + k\cdot \left(2^{m+1} + \frac{k}{2} - \frac{1}{2}\right)
            }{
                \frac{(2^{m+1}+4)(2^{m+1}-1)}{6} + \frac{k^2(k+1)}{2^{m+2}}
            }                                                                                                                         \\
             & \widesign{\geq} \frac{
                4^{m+1} + k\cdot \left(2^{m+2} + k\right)
            }{
                \frac{4^{m+1}}{3} + \frac{k^3}{2^{m+1}}
            }                                                                                                                         \\
             & \widesign{=} \frac{
                1 + \frac{k}{2^{m+1}}\cdot \left(2 + \frac{k}{2^{m+1}}\right)
            }{
                \frac{1}{3} + \frac{k^3}{2^{3m+3}}
            }                                                                                                                         \\
             & \widesign{=} \frac{
                1 + x\cdot \left(2 + x\right)
            }{
                \frac{1}{3} + x^3
            }                                                                                                                         \\
        \end{aligned}
    \]
    We define \(\rho(x)\coloneqq\lim_{m\to\infty} \rho_m(x)\) and find numerically that \(\rho(x)\) is maximized at \(x_{\max} \approx 0.44\) with value \(\rho(x_{\max}) > 4.954\).
    It remains to argue why this value is a lower bound.

    Recall that \(x\in(0,1)\) is the fraction of the final phase that is completed, so it must be chosen such that the number of steps of the final incomplete phase \((2^{m+1} x)\) is an integer.
    To achieve this we can round \(x_m \coloneqq \lfloor 2^{m+1}x_{\max}\rfloor\cdot2^{-(m+1)}\) so that we have \(x_m \xrightarrow{m \to \infty} x_{\max}\).

    It can be shown that \((\rho_m)_{m\in\N}\) converges uniformly to \(\rho\) and that \(\rho\) is continuous in a neighborhood of~\(x_{\max}\), which implies that we can take both limits simultaneously to get
    \[
        \lim_{m\to\infty} \rho_m(x_m) = \rho(x_{\max}) > 4.954\,,
    \]
    giving us the desired lower bound on the competitive ratio of \Scaling.
\end{proof}

\section{General Lower Bound for \texorpdfstring{\PHDProblem}{Incremental Selection from Decreasing Sequences}}\label{sec:general_lower_bound}

\newcommand{\sel}[1]{\operatorname{select}(#1)}
\newcommand{\maxvalsymbol}{F^\star}
\NewDocumentCommand{\maxval}{m m}{\maxvalsymbol(#2\mid#1)}
\newcommand{\bestsymbol}{x^\star}
\NewDocumentCommand{\best}{m m}{\bestsymbol(#2\mid#1)}

We finally establish a lower bound of \(8/5\) that applies to every incremental algorithm.
To do so, we consider the instance in~\autoref{fig:general_lower_bound}.
Formally, we let \(n \coloneqq 148\) and construct \(S \in \Z*^{n \times n}\) by vertically concatenating square blocks of sizes \(W \coloneqq \{1, 3, 6, 11, 20, 37, 70\}\), each padded on the right with zeros to a width of~\(n\), where every entry of the block of size~\(w\) has a value of~\(v_w\) given by
\[
    (v_1, v_3, v_6, v_{11}, v_{20}, v_{37}, v_{70})
    \coloneqq
    (6028, 3765, 2694, 1834, 1290, 910, 650)\,.
\]
We then assume towards a contradiction that there is an algorithm~\ALG that is \(8/5\)-competitive in general, and thus on~\(S\) in particular.
We denote by~\(\pi\) the permutation that \ALG produces on~\(S\).

To derive a contradiction from the assumed existence of~\ALG, we analyze the competitive ratio of~\(\pi\) on~\(S\) after \(w\) steps for each \(w \in W\).
To this end, consider an alternative permutation~\(\pi_w\) that selects every row from the block of size~\(w\) in the first \(w\) steps.
The optimum value for a time horizon of~\(w\), realized by some optimum permutation~\(\OPTk[w]\), is at least \(\Tk[w][\OPTk[w]] \ge \Tk[w][\pi_w] = \Tnum(w) \cdot v_w\).
Since \(\Tk\in\Z\) for every~\(k\in[n]\), we can round up to the nearest integer, and find that \(\pi\) must satisfy
\begin{equation}\label{eq:lower_bound_necessary_condition}
    \Tk[w][\pi]
    \ge \left\lceil\frac{5}{8} \cdot \Tk[w][\pi_w]\right\rceil
    = \left\lceil\frac{5}{8} \cdot \Tnum(w) \cdot v_w\right\rceil
    \eqqcolon b_w
\end{equation}
for every \(w\in W\) simultaneously.

Instead of considering~\(\pi\) directly, we use the following observation.
\begin{lemma}\label{lem:lower_bound_pi_to_select}
    The permutation \(\pi\) can be characterized by the number of rows that it selects from each block within the first \(T \coloneqq \max W = 70\) steps.
\end{lemma}
\begin{proof}
    The order of sequences selected beyond the first~\(T\) steps does not affect the objective value, as every sequence is zero from step \(T + 1\) onward, so we may assume without loss of generality that \(\pi\)~is increasing in the range \(\{T + 1, \ldots, n\}\).
    Consider now a prefix of length~\(T\) of~\(\pi\) and assume that it is not increasing, that is, there are indices \(1 \leq i < j \leq T\) such that \(\pi(i) > \pi(j)\).
    If \(S_{\pi(i)} = S_{\pi(j)}\), meaning the same block is selected in steps \(i\)~and~\(j\), then transposing entries \(i\) and~\(j\) in~\(\pi\) does not alter the objective value.
    Otherwise, we have that \(S_{\pi(i)} = v_b \cdot \mathds 1_{\le b}\) and \(S_{\pi(j)} = v_a \cdot \mathds 1_{\le a}\) for sizes \(a, b \in W\) with \(a < b\), implying \(v_a > v_b\).
    If \(i > b\) or \(j > a\), then no value is ever obtained from the row chosen in iteration \(i\) or~\(j\), respectively, while there must be a row~\(r\) in the block of size~\(T\) that is not selected within the first \(T\)~steps by the empty pigeonhole principle.
    It follows that transposing entry~\(i\) (respectively~\(j\)) with \(\pi^{-1}(r) > T\) would increase the objective value, and so we may assume without loss that \(i \leq b\) and \(j \leq a\), which implies~\(i < j \leq a < b\).
    It follows that after \(t\)~steps, rows \(\pi(i)\) and~\(\pi(j)\) together have contributed a value of
    \begin{align*}
        \sum_{k=i}^t S_{\pi(i)}(k) + \sum_{k=j}^t S_{\pi(j)}(k)
         & = \left( \sum_{k=j}^t S_{\pi(i)}(k) + \sum_{k=i}^{j-1} S_{\pi(i)}(k) \right) + \left( \sum_{k=i}^t S_{\pi(j)}(k) - \sum_{k=i}^{j-1} S_{\pi(j)}(k) \right) \\
         & = \sum_{k=j}^t S_{\pi(i)}(k) + \sum_{k=i}^t S_{\pi(j)}(k) + \sum_{k=i}^{j-1} \bigl( v_b - v_a \bigr)                                                      \\
         & < \sum_{k=j}^t S_{\pi(i)}(k) + \sum_{k=i}^t S_{\pi(j)}(k)\,,
    \end{align*}
    so that transposing entries \(i\) and~\(j\) in~\(\pi\) would improve the objective value of~\(\ALG\).
    We may thus assume that \(\pi\)~is also increasing in the range \(\{1, \ldots, T\}\).
    Hence, \(\pi\)~can be characterized by the set of rows selected in this range, and by extension \(\ALG\)~can be specified by the number of rows that it selects from each block within the first \(T\)~steps.
\end{proof}
In particular, after selecting a row from a block of size \(w\in W\), we may assume that \(\pi\)~does not select any row from blocks of sizes smaller than~\(w\).
Given \autoref{lem:lower_bound_pi_to_select}, \(\pi\) is characterized by \(\sel{w} \coloneqq |\{i\in[T]\;:\; S_{\pi(i)} = v_w\cdot\mathds 1_{\le w}\}|\), the number of rows it selects from each block of size \(w \in W\).
Next, we show how to compute the maximum value achievable by an algorithm that has already made some initial choices.
We write \(\maxval{x_1,\ldots,x_k}{t}\) for the maximum value achievable after \(t\)~time steps by any algorithm that selects exactly \(x_i\)~rows from the \(i\)-th block in order of increasing sizes.
For small enough~\(t\), this value can be calculated as follows.
\begin{lemma}\label{lem:lower_bound_max_value_function}
    Let \(w_i\)~be the \(i\)-th smallest size in~\(W\) and \(k \leq |W|\).
    Let \(r_i \coloneqq \min\{w_i, t\} - \sum_{j=1}^{i-1} x_j\) be the \emph{remaining width} of the \(i\)-th block until step \(t\).
    Assume further that \(t \le w_{k+1}\).
    Then, for every \(i \in [k]\) and all~\(0 \leq x_i \leq r_i\), we have that
    \[
        \maxval{x_1,\ldots,x_k}{t}
        = \sum_{i=1}^k \bigl( \Tnum(r_i) - \Tnum(r_i - x_i) \bigr) v_i + \Tnum(r_{k+1}) v_{k + 1}\,.
    \]
\end{lemma}
\begin{proof}
    We first argue the more general claim that, if we do \emph{not} assume \(t \le w_{k+1}\), then
    \[
        \maxval{x_1,\ldots,x_k}{t}
        = \sum_{i=1}^k \bigl( \Tnum(r_i) - \Tnum(r_i - x_i) \bigr) v_i + \max_{0 \leq x_{k+1} \leq r_{k+1}} \cdots \max_{0 \leq x_{|W|} \leq r_{|W|}} \sum_{i={k+1}}^{|W|} \bigl( \Tnum(r_i) - \Tnum(r_i - x_i) \bigr) v_i\,.
    \]
    To see this, note that if the algorithm selects from a block of size~\(w\) for the first time in iteration~\(\ell + 1\), then the first \(\ell\)~columns of the block, as well as any column beyond the time horizon of~\(t\), will not contribute to the objective value.
    The maximum number of nonzero entries that can be extracted from the block is thus \(\Tnum(r)\) for \(r \coloneqq \min\{t, w\} - \ell\).
    However, \(\Tnum(r - x)\) of these entries will not be collected when selecting only \(x \leq r\) rows from the block.
    The equality thus follows from summing the fixed contributions of the first \(k\)~blocks and maximizing over the remaining blocks.

    To now derive the statement, observe that if \(t \le w_{k+1}\), then it is possible to allocate every remaining selection to the block of size~\(w_{k+1}\).
    Since this block has the largest value among the remaining blocks, and that value can be extracted in each step up to time~\(t\), doing so attains the maximum.
\end{proof}
We proceed to argue that for relevant time frames, \(\best{x_1,\ldots,x_k}{t}\) is concave in~\(x_k\) when all other arguments are fixed.
Finding the~\(x_k\) that attains the maximum will allow us to identify regions of monotonicity and simplify the proof of \autoref{thmt@@thmGeneralLowerBound}.
\begin{lemma}\label{lem:lower_bound_convexity}
    If \(w_k \leq t \leq w_{k+1}\), then \(\maxval{x_1,\ldots,x_k}{t}\) is strictly concave in~\(x_k\) and attains its unique maximum at
    \[
        \best{x_1,\ldots,x_{k-1}}{t} \coloneqq w_k + \frac{1}{2} - \frac{(t-w_k)v_{k+1}}{v_k - v_{k+1}} - \sum_{j=1}^{i-1} x_j\,.
    \]
\end{lemma}
\begin{proof}
    Since \(r_{k+1} = r_k + t - w_k - x_k\), we have that
    \begin{align*}
           & \maxval{x_1,\ldots,x_k}{t}                                                                                                                                                                                                                       \\
        =~ & \underbrace{\sum_{i=1}^{k-1} \bigl( \Tnum(r_i) - \Tnum(r_i - x_i) \bigr) v_i + \Tnum(r_k) v_k}_{\eqqcolon\,c} + \bigl( \Tnum(\underbrace{\vphantom{\sum_{i=1}^{k-1}}r_k + t - w_k}_{\eqqcolon\,a} - x_k) v_{k + 1} - \Tnum(r_k - x_k) v_k \bigr) \\
        =~ & \frac{1}{2} \bigl( (a - x_k) (a - x_k + 1) v_{k+1} - (r_k - x_k) (r_k - x_k + 1) v_k \bigr) + c                                                                                                                                                  \\
        =~ & \frac{1}{2} \bigl( (v_{k+1} - v_k) x_k^2 + \bigl( (2 r_k + 1) v_k - (2a + 1) v_{k+1} \bigr) x_k + (a^2 + a) v_{k+1} - (r_k^2 + r_k) v_k \bigr) + c\,.
    \end{align*}
    This is a quadratic function in~\(x_k\), which is strictly concave as \(v_{k+1} < v_k\).
    Its maximum is indeed found at
    \[
        \frac{(2r_k + 1)v_k - (2a + 1)v_{k+1}}{2(v_k - v_{k+1})}
        = w_k + \frac{1}{2} - \frac{(t-w_k)v_{k+1}}{v_k - v_{k+1}} - \sum_{j=1}^{i-1} x_j\,. \qedhere
    \]
\end{proof}

Using Lemmas \ref{lem:lower_bound_pi_to_select}, \ref{lem:lower_bound_max_value_function}, and~\ref{lem:lower_bound_convexity}, we can now prove our final result.

\thmGeneralLowerBound*
\begin{proof}
    Recall that \(\pi\) must satisfy \eqref{eq:lower_bound_necessary_condition}, that is \(\Tk[w][\pi] \ge b_w\) with \(b_w = \lceil(5/8) \cdot \Tnum(w) \cdot v_w\rceil\), for every \(w\in W\) simultaneously.
    We compute
    \[
        (b_1, b_3, b_6, b_{11}, b_{20}, b_{37}, b_{70}) = (3768, 14119, 35359, 75653, 169313, 399832, 1009532)
    \]
    and show that \eqref{eq:lower_bound_necessary_condition} forces certain values of \(\sel{w}\) for each \(w\in W\), eventually leading to a contradiction.

    \paragraph*{\(\bm{\mathrm{select}(1) = 1}\).}
    Not selecting the element in the first block leads to
    \[
        \Tk[1]
        \le \maxval{0}{1}
        \overset{\text{Lem. }\ref{lem:lower_bound_max_value_function}}{=} \Tnum(1)\cdot v_3
        = 3765 < 3768 = b_1\,,
    \]
    contradicting \eqref{eq:lower_bound_necessary_condition}, hence we must have \(\sel{1} = 1\).

    \paragraph*{\(\bm{\mathrm{select}(3) = 1}\).}
    If \(\sel{3} \in\{0,2\}\), then we obtain either
    \begin{align*}
        \Tk[3] = \maxval{1,0}{3} & = \Tnum(1) \cdot v_1 + \Tnum(2) \cdot v_6 = 6028 + 3 \cdot 2694 = 14110 < b_3~\text{or} \\
        \Tk[6] = \maxval{1,2}{6} & = \Tnum(1) \cdot v_1 + \Tnum(2) \cdot v_3 + \Tnum(3) \cdot v_6 = 33487 < b_6\,,
    \end{align*}
    so it must be that \(\sel{3} = 1\) and thus \(\Tk[2] = v_1 + v_3\).

    \paragraph*{\(\bm{\mathrm{select}(6) = 2}\).}
    For the block of size~\(6\), we get
    \begin{align*}
        \maxval{1,1,0}{6}  & = \Tk[2] + \Tnum(4)\cdot v_{11} = 31898 < b_{6}\,,                                               \\
        \maxval{1,1,1}{6}  & = \Tk[2] + \bigl(\Tnum(4) - \Tnum(3)\bigr) v_{6} + \Tnum(3) v_{11} = 35338 < b_{6}\,,~\text{and} \\
        \maxval{1,1,4}{11} & = \Tk[2] + \Tnum(4) v_{6} + \Tnum(5) v_{11} = 68008 < 75653 = b_{11}\,,
    \end{align*}
    so that \(\sel{6} \in \{2, 3\}\).
    The case of \(\sel{6} = 3\) can be ruled out as follows.
    First, observe that
    \[
        \best{1,1,3}{11} = 11 + \frac{1}{2} - \frac{(11 - 11) 1834}{1834 - 1290} - 5 = 6.5\,.
    \]
    As \(\maxval{x_1,\ldots,x_k}{t}\) is strictly concave in~\(x_k\), this implies that \(\maxval{1,1,3,x_4}{11}\) is increasing in \(x_4\) up to~\(x_4 = 6\).
    This means that if we can show that \(\maxval{1,1,3,x}{11} < b_{11}\) for some \(x \le 6\), then it holds for all \(x_4\le x\).
    Similarly, because
    \[
        \best{1,1,3}{20} = 11 + \frac{1}{2} - \frac{(20 - 11) 1834}{1834 - 1290} - 5 < -23 < 0\,,
    \]
    we know that \(\maxval{1,1,3,x_4}{20}\) is decreasing in~\(x_4\), and so if we can show that \(\maxval{1,1,3,y}{20} < b_{20}\) for some \(y\), then it holds for all \(x_4 \ge y\).
    Letting \(x=4\) and \(y=5\), we obtain
    \[
        \maxval{1,1,3,4}{11} = 74686 < b_{11}
        \quad\text{while}\quad
        \maxval{1,1,3,5}{20} = 145434 < 169313 = b_{20}\,,
    \]
    and so it must be that \(\sel{6} = 2\).

    \paragraph*{\(\bm{\mathrm{select}(11) = 3}\).}
    Using the same convexity argument we obtain \(\sel{11} \in \{3, 4\}\), as
    \[
        \best{1,1,2}{11} = 7.5
        \qquad\text{and}\qquad
        \best{1,1,2}{20} < -22\,,
    \]
    while
    \[
        \maxval{1,1,2,2}{11} = 75608 < b_{11}
        \quad\text{and}\quad
        \maxval{1,1,2,5}{20} = 163406 < b_{20}\,.
    \]
    The case of \(\sel{11} = 4\) can again be ruled out, as
    \[
        \best{1,1,2,4}{20} = 16.5
        \qquad\text{and}\qquad
        \best{1,1,2,4}{37} < -45\,,
    \]
    while \(b_{37} = 399832\) yields
    \[
        \maxval{1,1,2,4,7}{20} = 167684 < b_{20}
        \qquad\text{and}\qquad
        \maxval{1,1,2,4,8}{37} = 370694 < b_{37}\,,
    \]
    hence we must have that \(\sel{11} = 3\).

    \paragraph*{\(\bm{\mathrm{select}(20)}\) is undefinable.}
    We now cannot find any value of \(\sel{20}\) that satisfies \eqref{eq:lower_bound_necessary_condition}.
    We have \(\sel{20} \in \{6, 7\}\), since
    \[
        \best{1,1,2,3}{20} = 17.5
        \qquad\text{and}\qquad
        \best{1,1,2,3}{37} < -44\,,
    \]
    while
    \[
        \maxval{1,1,2,3,5}{20} = 169138 < b_{20}
        \qquad\text{and}\qquad
        \maxval{1,1,2,3,8}{37} = 393698 < b_{37}\,.
    \]
    However, neither choice is feasible, as we have \(b_{70} = 1009532\) and obtain
    \[
        \begin{alignedat}{3}
            \best{1,1,2,3,6}{37} & = 24.5\,,                       &
            \best{1,1,2,3,6}{70} & = -91\,,                          \\
            \best{1,1,2,3,7}{37} & = 23.5\,,\qquad\text{and}\qquad &
            \best{1,1,2,3,7}{70} & = -92\,,
        \end{alignedat}
    \]
    alongside
    \[
        \begin{alignedat}{3}
            \maxval{1,1,2,3,6,12}{37} & = 399418 < b_{37}\,,                       &
            \maxval{1,1,2,3,6,13}{70} & = 1003138 < b_{70}\,,                        \\
            \maxval{1,1,2,3,7,16}{37} & = 399608 < b_{37}\,,\qquad\text{and}\qquad &
            \maxval{1,1,2,3,7,17}{70} & = 894778 < b_{70}\,.
        \end{alignedat}
    \]
    It follows that \(\pi\)~cannot simultaneously satisfy \eqref{eq:lower_bound_necessary_condition} for every time horizon \(t \in W\), and thus \ALG cannot be \(8/5\)-competitive on all instances.
\end{proof}

\section*{Acknowledgements}
This work was initiated during the 5th Workshop on Recent Trends in Discrete Mathematics.
We would like to thank Sven Jäger and Max Klimm for suggesting the use of a scaling algorithm and the anonymous reviewers for their helpful remarks.
Supported by DFG grant DI 2041/2-2.

\paragraph*{AI Disclosure}
No LLMs were used in the making of this paper.

\bibliography{bibliography}
\end{document}